%% file: main.tex
\documentclass[twocolumn]{aastex631}
\usepackage{amsmath}
\shorttitle{Asteroid sizes and shapes from Gaia DR4 angular sizes}
\shortauthors{Chawla}

\newcommand{\gdr}{\textit{Gaia}~DR4}
\newcommand{\asize}{\texttt{angular\_size}}

\begin{document}

\title{Sizes, shapes and spin axes of asteroids from the image-profile angular sizes in \textit{Gaia} Data Release 4}

\author[0009-0009-6806-8566]{Sehaj Hitesh Chawla}
\affiliation{Independent Researcher, Chicago, IL, USA}
\correspondingauthor{Sehaj Hitesh Chawla}
\email{sehaj.chawla44@gmail.com}

\begin{abstract}
For every transit of a solar-system object across the focal plane of \textit{Gaia}, \gdr\ gives the radius of a Lommel--Seeliger sphere fitted to the along-scan image profile. The DR4 documentation compares the median values with the known sizes of planetary satellites and asteroids. We extend that comparison and use the individual transits to fit shapes and spin axes. Converted to kilometers with the observer distance implied by the reduced magnitudes, the median radii of the four large Uranian satellites agree with the \textit{Voyager} values to within about 2\%. For asteroids, the median sizes are unbiased down to an apparent radius of about 0.25 along-scan pixel (15~mas) when every transit is used. Their ratio to thermal-infrared diameters varies with albedo and apparent brightness: dark asteroids come out 3--10\% smaller, and bright ones 16--24\% larger at 0.20--0.30~pixel but only 3--6\% larger above 0.4~pixel. We fitted a rotating triaxial ellipsoid with a free spin axis and a fixed period to the widths of 1{,}301 asteroids. For the 42 asteroids imaged with VLT/SPHERE, the volume-equivalent diameters have a median ratio of 0.998 to the SPHERE values with an rms scatter of 4.4\%, and the axis ratios $c/a$ correlate with the SPHERE ones with $r=0.90$. Simulations of spheres with each object's sampling and noise show that 117 objects are significantly non-spherical. For the 91 of these that are well resolved and have usable sizes, the spin axes lie a median of $9^\circ$ from published poles. After a scan of the rotation period, the widths alone determine the sense of rotation for only 31 of them. We provide the catalog with flags for usable sizes and shapes.
\end{abstract}

\keywords{Asteroids (72) --- Main belt asteroids (2036) --- Asteroid rotation (2211) --- Astrometry (80) --- Catalogs (205)}

\section{Introduction}\label{sec:intro}

Most asteroid diameters come from thermal-infrared surveys. IRAS, AKARI and WISE/NEOWISE convert the emitted flux into a size through a thermal model, and the model's assumptions about beaming, surface roughness and shape limit the accuracy of an individual diameter to roughly 10\% \citep{1998Icar..131..291H,2011ApJ...736..100M,2011ApJ...741...68M,2011PASJ...63.1117U}. More direct sizes come from stellar occultations, which have become routine in the \textit{Gaia} era \citep{2007A&A...474.1015T,2020MNRAS.499.4570H}, and from disk-resolved imaging with adaptive optics or from spacecraft. Imaging reaches only a few dozen of the largest bodies \citep{2017A&A...601A.114H,2021A&A...654A..56V}, so volume-equivalent diameters accurate to a few percent exist for comparatively few asteroids. Bulk densities, and hence most constraints on asteroid interiors, depend on such diameters \citep{2012P&SS...73...98C}.

\textit{Gaia} \citep{2016A&A...595A...1G} scans the sky continuously and reads its CCDs in time-delayed integration, so each passage of an object across the focal plane (a transit) yields a one-dimensional image profile along the scan (AL) direction. The AL pixel subtends 59~mas, while main-belt asteroids larger than about 100~km subtend tens of milliarcseconds, so these asteroids are marginally resolved in every transit. Before launch, simulations of asteroid signals on the focal plane showed that the profiles would carry size information \citep{2005ESASP.576..289D,2006AdSpR..38.1961D}. Fine-guidance-sensor interferometry with the \textit{Hubble Space Telescope} had already recovered sizes and elongations from one-dimensional profiles of marginally resolved asteroids \citep{2003A&A...401..733T}. \textit{Gaia} DR2 provided astrometry and photometry of solar-system objects \citep{2018A&A...616A..13G}, and DR3 added reflectance spectra \citep{2023A&A...674A..12T,2023A&A...674A..35G}. Data Release 4 \citep[\gdr;][]{2026arXiv261206191G} provides in addition, for every transit, the field \asize: the radius of a Lommel--Seeliger sphere fitted to the AL image profile by the \textit{Gaia} Data Processing and Analysis Consortium (DPAC). The DR4 documentation \citep{2026GDR4doc} describes the fit and validates its output: the median radii of planetary satellites agree with their known sizes, the asteroid sizes show no bias against literature diameters above about 15~mas, the large trans-Neptunian objects come out two to three times too large, and the authors caution that the angular size describes the image rather than the body. The DR4 solar-system papers use catalog diameters to model the offset between photocenter and barycenter, search the astrometric residuals for binaries \citep{2026arXiv261204628G}, and derive spins and shapes from the photometry \citep{2026arXiv261205482C}.

The documentation also shows for (4) Vesta that the radii of individual transits vary with the projected AL dimension of the body \citep[][Figure 12.27]{2026GDR4doc}. Here we use this property: we fit the angular sizes of the individual transits with rotating ellipsoids to obtain shapes and spin axes, which to our knowledge has not been done before. Each transit samples the width of the body along a different direction on the sky and at a different rotational phase. For a known rotation period, the series of widths therefore constrains a triaxial shape and the orientation of the spin axis. This is the size-based counterpart of lightcurve inversion \citep{2001Icar..153...24K} and of its application to sparse photometry \citep{2018A&A...617A..57D,2023A&A...675A..24D}, and it does not use the brightness. Sections~\ref{sec:data} and \ref{sec:calib} describe the data and the calibration with planetary satellites and thermal diameters. Section~\ref{sec:shape} presents the ellipsoid inversion and tests it with simulations. In Section~\ref{sec:valid} we compare our diameters, axis ratios and spin axes with adaptive-optics, spacecraft, thermal and lightcurve results, and in Section~\ref{sec:results} we discuss the catalog.

\section{Data}\label{sec:data}

\subsection{Angular sizes}
We selected from \texttt{gaiadr4.sso\_observation} every object with at least one transit in which \asize\ exceeds five times its formal error. We then downloaded all transits of these objects, whatever their signal-to-noise ratio (S/N). The query returned 1{,}827 objects: 1{,}810 asteroids, Hildas and Jupiter Trojans, five trans-Neptunian objects and 12 planetary satellites. Ganymede (one transit) and Titan (three) have no magnitudes in the archive, which we need to derive their distances (Section~\ref{sec:geom}), and we dropped them. The archive gives \asize\ and the astrometry for each CCD of a transit. We collapsed these rows to one per transit by grouping on \texttt{source\_id} and \texttt{transit\_id}, averaging the epoch, positions and scan angle, and keeping the transit-level magnitudes, phase angle and angular size. This left 60{,}088 transits between 2014 July and 2020 January.

The documentation gives the unit of \asize\ as the pixel, and we took it to be the nominal AL pixel of 58.933~mas; the satellites confirm this (Section~\ref{sec:moons}). The archive gives the unit of the phase angle as degrees, but the values are in radians. The data model describes \asize\ as the apparent semimajor axis of a triaxial ellipsoid, whereas the processing chapter of the documentation states that the released values are the radii of the best-fitting spheres \citep{2026GDR4doc}; we follow the latter.

The released radii are always positive. We do not know whether the DPAC fit is bounded at zero or reports the absolute value of a signed estimate, and in our simulations we assumed the latter. At fixed magnitude the formal errors grow steeply toward small radii, which affects how the transits should be weighted (Section~\ref{sec:fit}). Because the selection requires one transit above five times its error, objects with few transits and small apparent sizes enter the sample preferentially when their noise scatters high; this matters below 0.2~pixel (Section~\ref{sec:bias}).

\subsection{Geometry}\label{sec:geom}
\gdr\ gives both the observed magnitude $G$ and the reduced magnitude $G_{\rm red}=G-5\log_{10}(r\Delta)$, from which the product of the heliocentric and observer distances follows. We combined $r\Delta=10^{(G-G_{\rm red})/5}$ with the barycentric position of \textit{Gaia} and the observed direction, and solved for $\Delta$ by bisection, taking $r$ from the solar-system barycenter instead of the Sun (a difference of at most 0.3\% in $r$). The phase angles implied by this geometry agree with the archived values to a median of $0.07^\circ$. The radius of the body in a transit is then $R=\rho\,p\,\Delta$, where $\rho$ is \asize\ in pixels and $p$ the angular size of a pixel. We call $\rho$ the apparent radius and $R$ the half-width, both for a single transit; for an object, $\rho_{\rm med}$ is the median of $\rho$ over its transits. For the shape modeling we corrected the epochs for light time and constructed the AL direction on the sky from the archived scan position angle, which is measured from north through east.

\subsection{Rotation periods}\label{sec:periods}
The ellipsoid fits need the sidereal rotation period, which we held fixed. From the October 2023 release of the Asteroid Lightcurve Database \citep[LCDB;][]{2009Icar..202..134W} we took, for each asteroid, the most recent sidereal period quoted with at least four decimals. We used it whenever it exists and otherwise took the period of the \gdr\ photometric inversion \citep{2026arXiv261205482C}. The two periods often disagree. Of the 792 catalog asteroids that have both, 103 differ by more than 0.1\%, and 168 differ enough to accumulate a phase error of more than a quarter of a rotation over the 66 months of DR4 data. Among them are (1) Ceres (12.004~h in DR4, against the 9.074~h used for the \textit{Dawn} shape model; \citealt{2016Natur.537..515P}), (4) Vesta (10.97~h, against 5.342~h; \citealt{2012Sci...336..684R}), (10) Hygiea (27.66~h, twice the literature value of 13.83~h) and (18) Melpomene (97.1~h, against 11.57~h).

\section{Calibration and regime of validity}\label{sec:calib}

\subsection{Planetary satellites}\label{sec:moons}
\begin{figure*}
\plotone{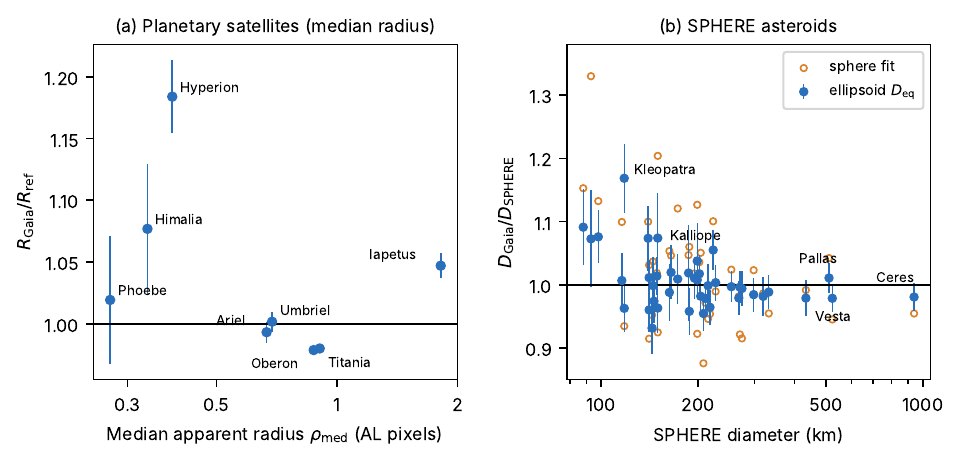}
\caption{(a) Ratio of the median \textit{Gaia} radius to the reference radius for the planetary satellites, against median apparent radius. Enceladus and Miranda, whose ratios are 2.0 and 2.4, are not shown. (b) Ratio of the \textit{Gaia} diameter to the SPHERE volume-equivalent diameter for the 42 asteroids of \citet{2021A&A...654A..56V}, against the SPHERE diameter. Blue: the ellipsoid diameter $D_{\rm eq}$ of Section~\ref{sec:shape}, with calibrated uncertainties. Orange: the diameter of the best-fitting sphere.\label{fig:validation}}
\end{figure*}

Ten planetary satellites remain in the sample (Table~\ref{tab:moons}; Figure~\ref{fig:validation}a). The DR4 documentation makes a similar comparison with median radii \citep{2026GDR4doc}; we repeat it with our own distances and give the statistical errors. The four large Uranian satellites are nearly spherical, were observed at phase angles below $3^\circ$, and have radii known accurately from \textit{Voyager} limb fits \citep{1988Icar...73..427T}. Ariel and Umbriel ($\rho_{\rm med}\approx0.7$~pixel) agree with these radii to better than 1\%. Titania and Oberon ($\rho_{\rm med}\approx0.9$~pixel) come out 2\% small, seven to eight times the statistical error of the median. The eleven SPHERE asteroids with $\rho_{\rm med}\ge1$~pixel give a median ratio of 0.984 (range 0.978--1.038; Section~\ref{sec:diam}), and the asteroids with predicted apparent radii above 1~pixel are below their thermal diameters (Section~\ref{sec:bias}). We therefore regard the widths of disks larger than about 0.9~pixel as biased low by about 2\% on average. We do not know the cause; limb darkening stronger than that of the Lommel--Seeliger template would act in this direction. There are exceptions: Pallas and Iris come out 1\% and 4\% large, and Iapetus is 5\% too large, which may reflect its oblate shape and its extreme albedo dichotomy.

Among the small irregular satellites, Phoebe is recovered to 2\%, while Himalia and Hyperion come out 8\% and 18\% too large. The reference radius of Himalia is uncertain \citep{2003Sci...299.1541P}, and Hyperion is highly elongated and rotates chaotically. Enceladus and Miranda are never observed more than about $35''$ and $10''$ from Saturn and Uranus, and their sizes are overestimated by factors of 2.0 and 2.4, probably because of scattered light from the planet. We did not use them further.

\begin{deluxetable}{lcccccccc}
\tablecaption{Planetary satellites: median \textit{Gaia} radius compared with the reference radius.\label{tab:moons}}
\tabletypesize{\scriptsize}
\tablehead{\colhead{Body} & \colhead{$N$} & \colhead{$N_5$} & \colhead{$\rho_{\rm med}$} & \colhead{$\Delta$} & \colhead{$R_{\rm Gaia}$} & \colhead{$R_{\rm ref}$} & \colhead{Ref.} & \colhead{Ratio}\\
 & & & \colhead{(px)} & \colhead{(au)} & \colhead{(km)} & \colhead{(km)} & & }
\startdata
\input{tab_moons.tex}
\enddata
\tablecomments{$N$: transits used; $N_5$: transits with \asize\ above five times its error. The uncertainty of the median is $1.2533\,\sigma/\sqrt{N}$, with $\sigma$ estimated from the median absolute deviation. References: T88, \citet{1988Icar...73..427T}; T10, \citet{2010Icar..208..395T}; P03, \citet{2003Sci...299.1541P}. For Himalia we use $\sqrt{75\times60}$~km from the \textit{Cassini} dimensions.}
\end{deluxetable}

\subsection{Median sizes and the truncation bias}\label{sec:bias}
\begin{figure}
\plotone{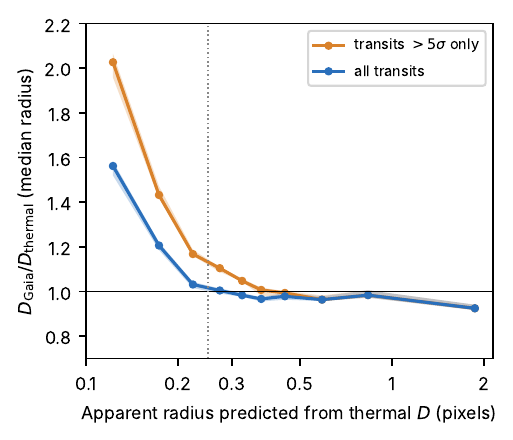}
\caption{Ratio of the \textit{Gaia} diameter from the median radius to the thermal diameter (NEOWISE where available, otherwise AKARI), against the apparent radius predicted from the thermal diameter, for the 1{,}080 asteroids with at least five transits above five times their error. Blue: all transits. Orange: only transits with \asize\ above five times its error. Shaded bands show bootstrap 68\% intervals of the binned medians (at least eight objects per bin); the dotted line marks 0.25~pixel.\label{fig:bias}}
\end{figure}

The simplest size estimate treats the body as a sphere. For the 42 asteroids imaged with VLT/SPHERE \citep{2021A&A...654A..56V}, the diameter of the best-fitting sphere reproduces the SPHERE volume-equivalent diameters with a median ratio of 1.02 but an rms scatter of 14\% (Figure~\ref{fig:validation}b). The mean width of an elongated body seen at many rotational phases and aspects is not a measure of its volume. A comparison with the thermal catalogs extends the test to fainter bodies. To avoid binning on the quantity being tested, we sorted the objects by the apparent radius that their thermal diameter predicts (Figure~\ref{fig:bias}). Between 0.25 and 1~pixel the median ratio of \textit{Gaia} to thermal diameters lies between 0.96 and 1.00, consistent with the absence of bias above about 15~mas (0.25~pixel) reported in the DR4 documentation \citep{2026GDR4doc}, and it is 0.92 for the 12 objects above 1~pixel. Below 0.2~pixel the \textit{Gaia} sizes are 21--56\% too large, partly because of the selection described in Section~\ref{sec:data} and partly because the figure includes only objects with at least five transits above five times their error, which favors objects whose noise scatters high.

If only transits with \asize\ above five times its error are kept, the bias begins near 0.4~pixel (orange curve in Figure~\ref{fig:bias}). This is a truncation effect: for faint objects only the transits that scatter high survive such a cut. For Phoebe, only 16 of 83 transits pass the cut, and its ratio is 1.40 with the cut and 1.02 without. A large apparent size is not sufficient either. The five trans-Neptunian objects in the sample have apparent radii of 0.4--1.0~pixel, and their radii come out between 1.2 (Pluto) and 2.0 (Eris) times the published values \citep{2011Natur.478..493S,2013A&A...555A..15F,2013ApJ...773...26B,2017Icar..287...12N,2017Natur.550..219O}, as the DR4 documentation also notes. Four of them are faint (median $G=17.5$--19.2). Pluto (median $G=14.4$) is a special case: Charon is at most 14~pixels away, but its offset along the scan is often only a few pixels, inside the window, so the image of Pluto is blended. We excluded all objects beyond 8~au from the catalog. Sizes are flagged as usable (\texttt{size\_ok}) only when the median apparent radius is at least 0.25~pixel, the median ratio of \asize\ to its formal error is at least 3, and the ellipsoid fit is well determined (Section~\ref{sec:diam}). This leaves 448 of the 1{,}301 catalog asteroids.

\subsection{Systematic effects}\label{sec:sys}
Main-belt asteroids move relative to the stars at a median of 6.9~mas~s$^{-1}$ (5--95\% range 1.4--18~mas~s$^{-1}$). During one CCD crossing (4.4~s) the image is therefore smeared along the scan by a median of 0.23~pixel, and by more than 0.56~pixel in 10\% of the transits. The DPAC signal model includes this motion: it convolves the image of the sphere with the point-spread function and with the known apparent motion of the object \citep{2026GDR4doc}. The tests below therefore check how well that model works; they do not look for an uncorrected effect. We estimated the AL smear for two thirds of the transits from the nearest other transit of the same object and divided each radius in kilometers by the median of its object, for the 118 objects with a median apparent radius above 0.5~pixel. Across quintiles of smear the median normalized radius ranges over 0.990--1.006, and a regression with a separate intercept for each object gives a slope of $2.3\pm0.9$\% per pixel of smear. When we refitted the SPHERE objects after removing a smear term of 4\% per pixel, about twice this slope, their diameters dropped by a median of 1.6\% and their spin axes moved by a median of $1.4^\circ$, while the scatter about the SPHERE diameters stayed the same. Any residual smear effect is thus contained in the systematic term derived in Section~\ref{sec:diam}, and we did not correct for it. A smear error depends on the scan direction relative to the motion and could imitate a shape, but in the same refit all 33 significant SPHERE objects stay significant, none is added, and $b/a$ and $c/a$ change by a median of 0.002 and 0.006 (at most 0.026).

The normalized radii increase slightly with phase angle: the medians are 0.998, 1.000, 1.003 and 1.009 in bins of $5^\circ$ between $10^\circ$ and $30^\circ$, and the regression slope is $0.17\pm0.06$\% per degree. They change by $-0.7\pm0.3$\% per magnitude over $G=6.6$--16.0, which is expected in part because a body is both brighter and wider when it shows a larger cross-section. The angle between the scan and the projected direction to the Sun is never below $45^\circ$, a consequence of the \textit{Gaia} scanning law, and the radii depend on it by only $-0.03\pm0.01$\% per degree. These trends amount to about 1\% over the ranges covered and are not corrected.

\section{Ellipsoid inversion}\label{sec:shape}

\subsection{Forward model}\label{sec:model}
The \asize\ value is the radius of a sphere whose Lommel--Seeliger image, convolved with the point-spread function for a solar-type spectrum \citep{2021A&A...649A..11R} and with the motion of the object, best matches the AL profile \citep{2026GDR4doc}. Only the AL direction is fitted. In the Lommel--Seeliger law the brightness of a surface element is proportional to $\mu_0/(\mu_0+\mu)$, where $\mu_0$ and $\mu$ are the cosines of the incidence and emission angles. At zero phase the disk is therefore uniformly bright, and its AL profile is a semicircle whose half-width is the radius. A triaxial ellipsoid at zero phase likewise projects onto the sky as a uniformly bright ellipse. Its AL profile is again a semicircle, with a half-width equal to the extent of the body along the scan. That extent is the support function $h(\hat{\mathbf u})=\max_{\mathbf x\in{\rm body}}\mathbf x\cdot\hat{\mathbf u}$, evaluated for the AL direction $\hat{\mathbf u}_{\rm AL}$ \citep[cf.][]{1984Icar...57..443O}. For an ellipsoid with semi-axes $a\ge b\ge c$,
\begin{equation}
h(\hat{\mathbf u})=\sqrt{a^2u_x^2+b^2u_y^2+c^2u_z^2},
\end{equation}
where $(u_x,u_y,u_z)$ are the components of $\hat{\mathbf u}$ in the body frame. Away from opposition the terminator redistributes the light within the disk, and the correspondence is only approximate. To quantify this we rendered Lommel--Seeliger ellipsoids with random orientations ($b/a=0.45$--0.95, $c/b=0.6$--1, Sun 40--$140^\circ$ from the scan direction) and computed the second moment of each AL profile. A fit to a marginally resolved image measures essentially this moment. We converted it to the radius of the Lommel--Seeliger sphere that has the same moment under the same illumination and compared that radius with $h(\hat{\mathbf u}_{\rm AL})$. The ratio has a median of 1.000 at all phase angles, with an rms scatter of 0.3\%, 1.0\% and 1.9\% at $10^\circ$, $20^\circ$ and $30^\circ$. \textit{Gaia} observes main-belt asteroids at phase angles of $11$--$25^\circ$ (5--95\% range), so the approximation adds about 1\% of scatter per transit and no bias. The argument assumes a marginally resolved image and does not hold for disks of a pixel or more (Section~\ref{sec:moons}). For a non-convex body the support function is that of its convex hull, which matters for bilobed objects (Section~\ref{sec:diam}).

\begin{figure*}
\plotone{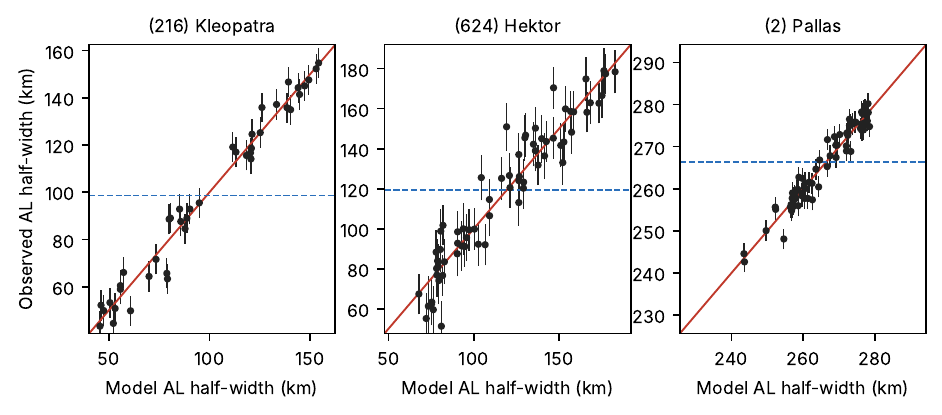}
\caption{Observed AL half-widths in kilometers ($\rho\,p\,\Delta$) against the half-widths predicted by the best-fitting ellipsoid, for (216) Kleopatra, (624) Hektor and (2) Pallas. Error bars are those used in the fit, including the fractional floor of Section~\ref{sec:fit}. The red line marks equality and the dashed blue line the radius of the best-fitting sphere. The largest predicted width is 3.4 times the smallest for Kleopatra and 2.7 times for Hektor. For Pallas the predicted widths span 14\% (rms 3.4\% about their mean), and the observed widths follow them.\label{fig:fits}}
\end{figure*}

The body rotates in a right-handed sense about the spin axis $\hat{\mathbf k}(\lambda,\beta)$ with sidereal period $P$ and phase $\phi_0$ at a reference epoch. A search over the whole sphere of $\hat{\mathbf k}$ therefore covers both senses of rotation. We modeled $\rho=h(\hat{\mathbf u}_{\rm AL})/(p\,\Delta)$ with six free parameters: $a$, $b/a$, $c/b$, $\phi_0$, $\lambda$ and $\beta$. Because $h$ is unchanged when the body is rotated by $180^\circ$, $\phi_0$ needs to cover only half a turn. We also fitted a sphere to the same data and used $\Delta\chi^2=\chi^2_{\rm sph}-\chi^2_{\rm ell}$ to measure how strongly the data prefer an ellipsoid. Figure~\ref{fig:fits} shows the result for three bodies.

\subsection{Fitting}\label{sec:fit}
We fitted every asteroid with at least 15 transits and a known period, 1{,}304 objects in all, using all of their transits. At a given magnitude the formal error of \asize\ is strongly anti-correlated with the measured value, so weighting by it would favor transits that happen to scatter high. For each object we instead modeled the formal error as a smooth function of magnitude, with $\log\sigma$ linear in $G$, and used this model in place of the individual errors. To it we added in quadrature a fractional floor $f\,R_0/(p\Delta)$, where $R_0$ is the median radius of the object. The floor absorbs departures of the real shape from an ellipsoid and any unmodeled systematics. We set $f$ to the smallest value, in the range $0\le f\le0.6$, for which the reduced $\chi^2$ of the ellipsoid fit does not exceed one; no object reached the upper limit. For 519 objects, 504 of them below 0.25~pixel, the modeled formal errors alone already give a reduced $\chi^2$ below one (median 0.39), and the floor is zero; none of them is in the shape sample. The median floor is 10\% overall and 7\% for $\rho_{\rm med}>0.6$~pixel.

Each fit started from a grid of 400 spin directions spread evenly over the sphere, 15 values of $b/a$ between 0.3 and 1, four values of $c/b$ and rotational phases in $7.5^\circ$ steps, with the scale $a$ solved analytically at each grid point. We refined the six best grid solutions by least squares, with $b/a$ bounded to 0.2--1 and $c/b$ to 0.15--1. We then recomputed the floor from the residuals, repeated the grid search with the new weights and refined the best four grid solutions together with the previous one. We made three such iterations. Neither the \gdr\ nor the literature poles were used as starting points. Uncertainties come from the covariance matrix at the solution, and we propagated the full covariance to the uncertainty of the volume-equivalent diameter $D_{\rm eq}=2(abc)^{1/3}$. Finally, we searched for the best solutions in two restricted regions: with the spin axis within $37^\circ$ of the antipode of the best axis (the opposite sense of rotation), and within $26^\circ$ of its mirror direction $(\lambda+180^\circ,\beta)$. Their $\chi^2$ excess over the best solution is $\Delta\chi^2_{\rm opp}$ and $\Delta\chi^2_{\rm mir}$. Three of the fitted objects lie beyond 8~au and were excluded (Section~\ref{sec:bias}). This leaves 1{,}301 asteroids, mostly in the main belt but including Hildas and Jupiter Trojans, with a median of 33 transits each.

\subsection{Significance}\label{sec:null}
\begin{figure*}
\plotone{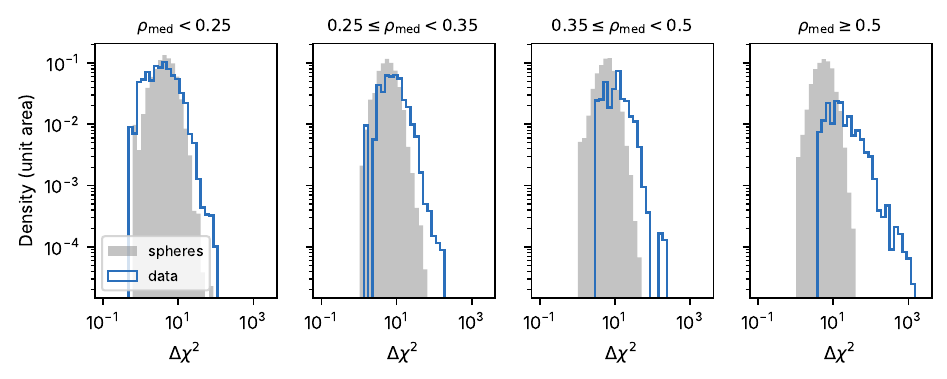}
\caption{Distribution of $\Delta\chi^2$ between sphere and ellipsoid fits for the real data (blue) and for simulated spheres with the same sampling and noise (gray), in four bins of median apparent radius. Each histogram is normalized to unit area; the data are 1{,}301 objects and the simulations several thousand.\label{fig:null}}
\end{figure*}

To calibrate $\Delta\chi^2$ we replaced the data of each object with a simulated sphere of radius $R_0$, using the object's own epochs, distances and error model including its floor, and took the absolute value of the noisy radii. We refitted each simulated data set with the full procedure. The $\Delta\chi^2$ distribution of these null fits depends on apparent size and on the number of transits, because for a small, noisy body an elongated model can absorb more of the noise (Figure~\ref{fig:null}). We therefore binned the null fits by their median apparent radius (boundaries at 0.25, 0.35 and 0.5~pixel) and number of transits (below and above 35), and compared each object with the null fits in its own bin. We ran three realizations of every object and up to 48 for the 276 objects in sparsely populated bins, so that every bin contains between 519 and 1{,}696 null fits.

If $k$ of the $M$ null fits in a bin have a $\Delta\chi^2$ at least as large as that of the object, its false-alarm probability is $(k+1)/(M+1)$. We call an object significantly non-spherical (hereafter significant) when this is at most 0.002. This gives 117 significant objects. A sphere is wrongly called significant with a probability of $\lfloor0.002(M+1)\rfloor/(M+1)$, which is 0.002 or slightly less, so we expect 2.2 false detections among the 1{,}301 objects, 0.4 of them among the 258 with $\rho_{\rm med}\ge0.35$~pixel. This estimate assumes that the null fits in a bin are interchangeable, which holds only approximately, and the count of significant objects is sensitive to the few largest null values: in seven of the eight bins $\lfloor0.002(M+1)\rfloor=1$, so that the threshold is the single largest null value of the bin. Binning the null fits by the bin of their parent object instead of their own apparent radius gives 120 significant objects, and resampling the simulated objects with replacement gives a 68\% range of 114--145.

As a check that does not assume Gaussian noise, we fitted a sphere to the real data of each of the 258 objects with $\rho_{\rm med}\ge0.35$~pixel, shuffled its standardized residuals among the transits, and refitted the result, twice per object. The null fits used the floor of the ellipsoid fit; the shuffled data use that of the sphere fit. The medians of $\Delta\chi^2$ in the two bins of apparent size are 7.5 and 7.2, against 7.4 and 7.4 for the null fits, and the 99th percentiles are 21 and 17, against 25 and 23. Of the 516 shuffled data sets, zero passed the significance test of its bin, against 1.0 expected. The ellipsoid fit to a simulated sphere returns a median $b/a$ of 0.55 below 0.25~pixel and 0.73, 0.81 and 0.90 in the larger bins. The fitted elongations of objects without a significant shape are therefore dominated by noise.

\subsection{Accuracy from injected shapes}\label{sec:inject}
\begin{figure*}
\plotone{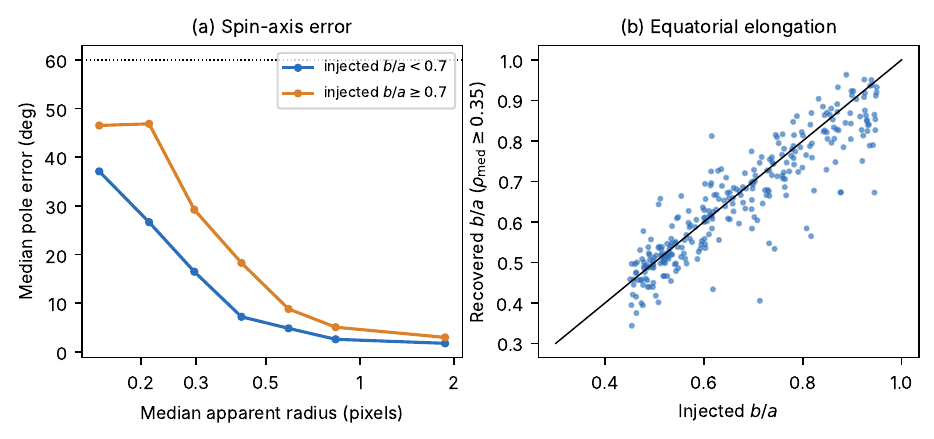}
\caption{Recovery of injected ellipsoids. (a) Median separation between the recovered and injected spin axes over all injections, detected or not, against median apparent radius, for injected $b/a$ below and above 0.7. Table~\ref{tab:inject} gives the smaller errors of the detected objects. The dotted line marks the median for random axes ($60^\circ$). (b) Recovered against injected $b/a$ for all injections with $\rho_{\rm med}\ge0.35$~pixel.\label{fig:inject}}
\end{figure*}

To learn how accurate the fitted parameters are, we replaced the data of every object with a simulated ellipsoid of the object's own volume-equivalent size, with $b/a$ drawn uniformly between 0.45 and 0.95, $c/b$ between 0.6 and 1, and an isotropically distributed spin axis. Each was refitted with the same procedure and counted as detected when it passed the significance test of the real object's bin. Table~\ref{tab:inject} and Figure~\ref{fig:inject} summarize the results. We draw the limit for usable shapes at 0.35~pixel. Above it 79--99\% of the shapes with $b/a<0.7$ are detected and the spin axes are recovered to 4--$7^\circ$. Below it fewer shapes are detected, and the axis ratios and diameters of those that are have rms errors of 0.1--0.2 and about 20\%; the fits return $b/a$ too low by 0.03--0.11 and $D_{\rm eq}$ too small by 3--10\% in the median. Shapes and spin axes are therefore flagged as usable (\texttt{shape\_ok}) only for significant objects with a median apparent radius of at least 0.35~pixel that also satisfy the size criteria. These 91 objects form the shape sample.

\begin{deluxetable*}{lcccccccc}
\tablecaption{Recovery of injected ellipsoids.\label{tab:inject}}
\tabletypesize{\scriptsize}
\tablehead{\colhead{$\rho_{\rm med}$} & \colhead{$N$} & \colhead{Det.} & \colhead{Det.} & \colhead{Pole} & \colhead{$b/a$} & \colhead{$c/a$} & \colhead{$D_{\rm eq}$} & \colhead{$D_{\rm eq}$}\\
\colhead{(px)} & & \colhead{($b/a<0.7$)} & \colhead{($b/a\ge0.7$)} & \colhead{(deg)} & \colhead{rms} & \colhead{rms} & \colhead{rms} & \colhead{offset}}
\startdata
\input{tab_inject.tex}
\enddata
\tablecomments{$N$: injected objects; Det.: fraction detected as significant, for injected $b/a$ below and above 0.7. One realization per object; at $\rho_{\rm med}\ge0.5$~pixel the binomial error of the detection fraction for $b/a\ge0.7$ is 0.06. The pole error (median separation between recovered and injected axes, ignoring the sense of rotation), the rms errors of $b/a$ and $c/a$, and the rms and median offset of $D_{\rm eq}$ refer to the detected objects.}
\end{deluxetable*}

\section{Validation}\label{sec:valid}

\subsection{Volume-equivalent diameters}\label{sec:diam}
All 42 asteroids of the SPHERE sample \citep{2021A&A...654A..56V} are in the catalog. They include most of the largest main-belt asteroids, although not all of them (Cybele, Camilla and Patientia, for example, are missing), and three are below 100~km. Our volume-equivalent diameters have a median ratio of 0.998 to the SPHERE values, with an rms scatter of 4.4\% and a scatter of 2.8\% from the median absolute deviation, scaled to a Gaussian $\sigma$ (Figure~\ref{fig:validation}b). The rms is 4.6\% for the 33 objects with significant shapes and 3.8\% for the others. For comparison, the NEOWISE diameters \citep{2011ApJ...741...68M} of the 33 SPHERE objects that have them scatter about the SPHERE values by 8.0\% (ours, 4.6\%), and the AKARI diameters of all 42 by 7.6\% (ours, 4.4\%). These large, bright asteroids are among the hardest targets for WISE, whose detectors saturate on them. With the formal uncertainties of $D_{\rm eq}$, $\chi^2/N$ of the differences from SPHERE is about 6, so we added 2.2\% of $D_{\rm eq}$ in quadrature, which brings it to one. Below 0.5~pixel no direct sizes exist to calibrate against, and the injections and the thermal diameters both show larger errors there. We measured the scatter of $\ln(D_{\rm eq}/D_{\rm NEOWISE})$ in bins of apparent size, attributed the part seen at $\rho_{\rm med}\ge0.5$~pixel to NEOWISE, and added the remaining excess in quadrature as a term $s_\rho$: 12\% for $\rho_{\rm med}<0.35$~pixel and 6\% for 0.35--0.5~pixel. The median calibrated uncertainty of the usable sizes is then 14\% for $\rho_{\rm med}=0.25$--0.35~pixel, 8.5\% for 0.35--0.5~pixel and 3.4\% above. This term is symmetric, whereas part of the scatter it describes is an albedo-dependent offset (Section~\ref{sec:thermal}).

For 70 faint objects with $\rho_{\rm med}\approx0.25$--0.4~pixel the scale of the ellipsoid is poorly determined. For 30 of them one axis ratio runs to the lower edge of its allowed range, and $D_{\rm eq}$ falls to a fraction of the sphere diameter, which itself stays close to the thermal value; the others have large uncertainties of $D_{\rm eq}$. For \texttt{size\_ok} we therefore also require that $b/a$ and $c/b$ lie above their lower bounds and that the uncertainty of $D_{\rm eq}$, before adding $s_\rho$, is at most 20\%.

The largest outlier among the SPHERE objects is (216) Kleopatra, 17\% too large. Kleopatra is a dog-bone-shaped body \citep{2018Icar..311..197S,2021A&A...653A..57M}, and the widths we measure are those of its convex hull, whose volume is considerably larger than that of the body. Without Kleopatra the rms scatter is 3.7\%. (22) Kalliope is 7\% too large. Its satellite, with a few percent of the flux and at most about 9~pixels away, may contribute; we have not modeled it. Ceres and Vesta both come out about 2\% small. For Ceres we find axes of $953\times932\times880$~km, against $966\times962\times892$~km from \textit{Dawn} \citep{2016Natur.537..515P}, and for Vesta $562\times535\times446$~km, against $573\times557\times446$~km \citep{2012Sci...336..684R}.

\subsection{Comparison with thermal diameters}\label{sec:thermal}
For the asteroids with usable sizes, the median ratio of $D_{\rm eq}$ to the NEOWISE diameter is 0.99 ($N=327$), and to the AKARI diameter 1.03 ($N=448$). The ratio depends on albedo. Table~\ref{tab:thermal} gives the ratio of the sphere diameter to the thermal diameter in bins of albedo and of the apparent radius predicted from the thermal diameter. We used the sphere diameter, which exists for every object, so that no cut on the quality of the ellipsoid fit enters. Dark asteroids ($p_V<0.06$) come out 3--10\% smaller than their thermal diameters at all apparent sizes. Bright ones ($p_V\ge0.15$) come out 16--24\% larger at 0.20--0.30~pixel and 3--6\% larger above 0.4~pixel.

This is not a truncation effect of low S/N. At the same predicted apparent size, the bright asteroids are brighter and better measured than the dark ones. At 0.2--0.3~pixel the 44 bright objects have a median $G$ of 13.7 and a median S/N of \asize\ of 14, and they come out 1.18 times their NEOWISE diameters; the 111 dark ones have $G=15.7$, S/N of 4 and a ratio of 0.93. The trend also survives when the NEOWISE ratio is binned by the independent AKARI albedo, which removes the anticorrelation between a thermal diameter and the albedo derived from it: we find 0.93, 0.97 and 1.10 in the three albedo bins below 0.4~pixel and 0.95, 0.96 and 1.03 above. A thermal diameter is close to a projected-area equivalent, which for typical axis ratios exceeds the volume-equivalent diameter by about 1\%; this accounts for only a small part of the deficit of dark objects.

We see four possible causes. Dark and bright regoliths depart in different ways from the Lommel--Seeliger limb profile that the fitted template assumes. The DPAC fit uses a point-spread function computed for a solar-type spectrum \citep{2026GDR4doc}, so a body of a different color leaves a width residual that the fit assigns to size; the bright objects are redder (median $G_{\rm BP}-G_{\rm RP}$ of 1.02 against 0.89). Effects in the image processing that depend on brightness, such as the change of window size with magnitude, would also act along this trend, because the bright objects are brighter at the same apparent size. Errors of the thermal diameters themselves contribute as well. A regression of $\ln(D_{\rm sphere}/D_{\rm NEOWISE})$ on $\log_{10}p_V$, $G$ and color for the 155 objects above 0.4~pixel gives $0.39\pm0.04$ per dex in albedo, $0.030\pm0.009$ per magnitude in $G$ and $-0.43\pm0.12$ per magnitude in color. The NEOWISE albedo is derived from the NEOWISE diameter, however, so an error of that diameter enters both sides. With the AKARI albedo instead ($N=155$) the albedo term is $0.14\pm0.06$ and the color term $-0.20\pm0.17$. Above 0.4~pixel the albedo dependence therefore persists, but the color term is not robust, and its negative sign (redder objects come out smaller) does not support the color explanation. Below 0.4~pixel, where the trend is strongest, albedo and apparent magnitude are strongly correlated at fixed predicted size ($r=-0.75$). A regression on $\log_{10}p_V$ and $G$ gives $0.31\pm0.03$ per dex and $-0.007\pm0.011$ per magnitude when the diameter and the albedo both come from NEOWISE ($N=329$), but $0.09\pm0.03$ and $-0.063\pm0.011$ with the NEOWISE diameter and the AKARI albedo ($N=329$), and $0.16\pm0.03$ and $-0.055\pm0.009$ with the AKARI diameter and the NEOWISE albedo ($N=312$). Once the diameter and the albedo come from different catalogs, most of the trend follows apparent magnitude. An error of the thermal diameter also produces such a magnitude term at fixed predicted size, and the present data cannot separate the four causes. The SPHERE sample, at large apparent sizes, shows the trend only weakly: the ratio to SPHERE is 0.98, 1.00 and 1.01 for the 9, 16 and 17 SPHERE objects in the three albedo ranges, while the NEOWISE diameters of the eight dark SPHERE objects are 5\% larger than the SPHERE values. We do not correct for the trend. The catalog flags the 70 asteroids with usable sizes, $\rho_{\rm med}<0.4$~pixel and a thermal albedo of 0.15 or more (\texttt{albedo\_warn}), whose sizes exceed the thermal diameters by 10--20\% in the median; which of the two is right is not known.

\begin{deluxetable}{lcccc}
\tablecaption{Median ratio of the \textit{Gaia} sphere diameter to the thermal diameter, by albedo and predicted apparent radius.\label{tab:thermal}}
\tabletypesize{\scriptsize}
\tablehead{\colhead{Catalog} & \colhead{$\rho_{\rm pred}$ (px)} & \colhead{$p_V<0.06$} & \colhead{$0.06$--$0.15$} & \colhead{$\ge0.15$}}
\startdata
NEOWISE & 0.20--0.25 & 0.97 (43) & 1.05 (37) & 1.21 (24) \\
 & 0.25--0.30 & 0.90 (68) & 0.99 (25) & 1.16 (20) \\
 & 0.30--0.40 & 0.92 (70) & 1.00 (23) & 1.07 (19) \\
 & $\ge0.40$ & 0.95 (88) & 0.98 (38) & 1.03 (29) \\
AKARI & 0.20--0.25 & 0.97 (64) & 1.06 (53) & 1.24 (39) \\
 & 0.25--0.30 & 0.95 (85) & 1.03 (31) & 1.22 (24) \\
 & 0.30--0.40 & 0.95 (79) & 1.05 (32) & 1.12 (25) \\
 & $\ge0.40$ & 0.95 (99) & 1.02 (57) & 1.06 (48) \\
\enddata
\tablecomments{$\rho_{\rm pred}$: apparent radius predicted from the thermal diameter. Numbers of objects in parentheses. Albedos are those of the respective catalog.}
\end{deluxetable}

\subsection{Axis ratios}
\begin{figure*}
\plotone{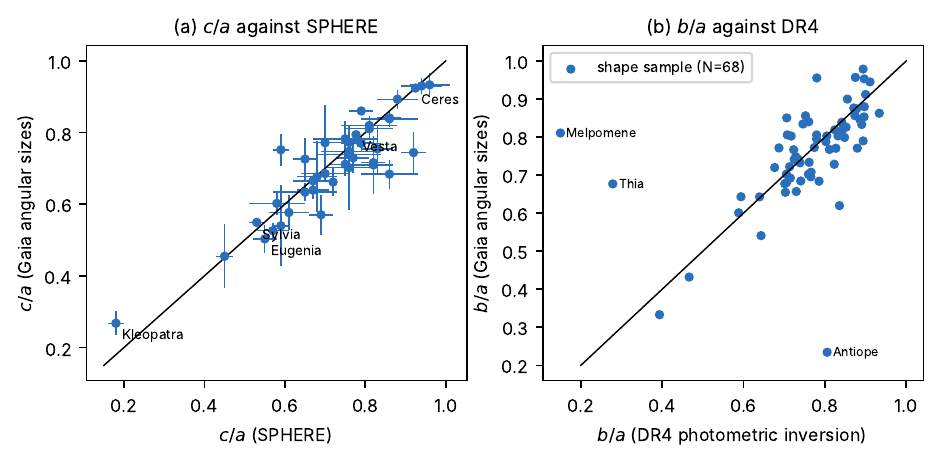}
\caption{(a) \textit{Gaia} $c/a$ against SPHERE $c/a$ for the 42 SPHERE asteroids, with formal uncertainties. (b) \textit{Gaia} size-based $b/a$ against the \gdr\ photometric $b/a$ for the shape sample; the three largest differences are labeled.\label{fig:axes}}
\end{figure*}

The axis ratio $c/a$ is constrained mainly by how the width changes with aspect. It correlates with the SPHERE values with $r=0.90$, a median offset of $-0.02$ and an rms difference of 0.07 (Figure~\ref{fig:axes}a). Kleopatra is again an outlier, with $c/a=0.27$ against 0.18. The equatorial elongation $b/a$ can be compared with the \gdr\ photometric inversion for 68 objects of the shape sample. The median difference is 0.00, and the rank correlation is 0.70 (Pearson $r=0.51$; Figure~\ref{fig:axes}b). Three objects with very different DR4 elongations, (18) Melpomene, (90) Antiope and (405) Thia, dominate the scatter, and without them $r=0.83$. DPAC flags the DR4 solutions of Melpomene and Thia as less reliable (Section~\ref{sec:dr4}). For seven objects of the shape sample $c/b$ reached its upper bound, so that $b=c$; their formal uncertainties of $c/a$ are not meaningful, and they are marked in Table~\ref{tab:shapes}. Outside the shape sample many values of $c/a$ are poorly constrained, and an uncertainty above about 0.1 indicates that $c/a$ is unconstrained.

\subsection{Spin axes}\label{sec:poles}
\begin{figure*}
\plotone{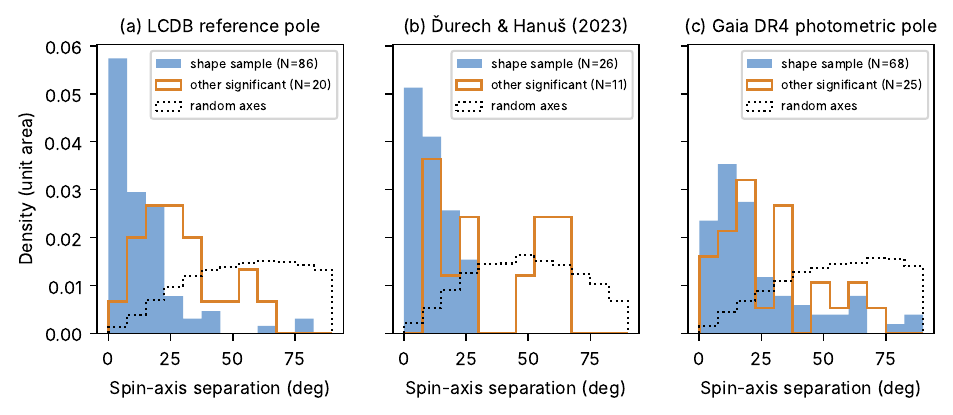}
\caption{Separation between our spin axes and (a) the LCDB reference poles, (b) the poles of \citet{2023A&A...675A..24D} and (c) the \gdr\ photometric poles. Blue: the shape sample. Orange: other significant objects. Each histogram is normalized to unit area. The dotted histograms show the distribution for random axes compared with the reference poles of the shape sample.\label{fig:poles}}
\end{figure*}

Our spin axes are derived from the widths alone, without photometry or prior poles but with a fixed period, and we compared them with published solutions (Figure~\ref{fig:poles}). For each asteroid we took one reference pole from the LCDB. We preferred poles from adaptive-optics (AO) or spacecraft models, then those from other lightcurve inversions, then inversions of \textit{Gaia} photometry, and took the most recent within each class. For two objects of the shape sample the LCDB has only poles from \textit{Gaia} photometry. We also compared with the \textit{Gaia} DR3 inversions of \citet{2023A&A...675A..24D} and with the \gdr\ poles. We measured separations between axes, ignoring the sense of rotation, which we discuss separately below, and where a source gives several solutions we used the closest one. For random axes compared with the same sets of reference poles the median separation would be about $55^\circ$.

For the 71 significant objects with $\rho_{\rm med}\ge0.5$~pixel, the median separation from the reference poles is $8^\circ$ and 87\% agree to better than $20^\circ$ (the medians are $18^\circ$ for 15 objects at 0.35--0.5~pixel and $26^\circ$ for 20 below 0.35~pixel). These values are about twice the errors found in the injections, which reflects both the departures of real bodies from ellipsoids and the errors of the reference poles. Over the shape sample the median separation is $8.8^\circ$ (86 objects), and 81\% agree to better than $20^\circ$. The median is $6.6^\circ$ for the 51 adaptive-optics and spacecraft poles and $16.4^\circ$ for the 35 others. Against \citet{2023A&A...675A..24D} it is $8.2^\circ$ (26 objects). The spin axes of Ceres and Vesta lie $3.8^\circ$ and $4.5^\circ$ from the \textit{Dawn} values. Hygiea is nearly spherical ($b/a=0.96$), so its widths constrain the axis poorly; it lies $26^\circ$ from the reference pole.

Eight objects of the shape sample lie more than $30^\circ$ from their reference pole (Table~\ref{tab:poleout}). For Pomona, Arethusa and Klymene a \textit{Gaia} photometric solution agrees with ours to 11--$19^\circ$ while the LCDB pole does not, and for Hypatia the \textit{Gaia} DR2 inversion of \citet{2019A&A...631A...2D} agrees with ours while the older reference pole does not. The reference pole of Kolga is itself an inversion of \textit{Gaia} DR2 photometry, and its \gdr\ pole agrees with ours. Pomona and Dembowska lie closer to the mirror $(\lambda+180^\circ,\beta)$ of their reference poles than to the poles themselves. Photometric inversion of objects near the ecliptic often cannot distinguish a pole from its mirror \citep{2006InvPr..22..749K}, and the widths are not entirely free of this ambiguity either. We cannot explain the case of Thisbe, whose reference pole comes from an adaptive-optics model. For objects whose axis agrees with the reference pole, $\Delta\chi^2_{\rm mir}$ has a median of 68 and falls below 30 for a tenth of them, so a value of a few tens does not by itself exclude the mirror solution.

\begin{deluxetable*}{lccccccccl}
\tablecaption{Objects of the shape sample more than $30^\circ$ from their LCDB reference pole.\label{tab:poleout}}
\tabletypesize{\scriptsize}
\tablehead{\colhead{Asteroid} & \colhead{$\rho_{\rm med}$ (px)} & \colhead{$\Delta\chi^2$} & \colhead{Pole source} & \colhead{LCDB} & \colhead{Mirror} & \colhead{D23} & \colhead{DR4} & \colhead{$\Delta\chi^2_{\rm mir}$} & \colhead{Comment}}
\startdata
\input{tab_poleout.tex}
\enddata
\tablecomments{Separations in degrees of our axis from the LCDB reference pole (LCDB), from the mirror $(\lambda+180^\circ,\beta)$ of that pole, from \v{D}urech \& Hanu\v{s} (2023; D23) and from the \gdr\ pole (DR4). $\Delta\chi^2_{\rm mir}$: $\chi^2$ excess of the best solution near the mirror of our axis.}
\end{deluxetable*}

The sense of rotation is much less secure than the axis, and the fixed period couples to it. The sidereal periods of the prograde and retrograde solutions of a photometric inversion differ by about $2P^2/P_{\rm orb}$, which over the DR4 baseline accumulates to two or three rotations for a main-belt orbit. Of the 86 objects in the shape sample with both an LCDB period and a reference pole, 68 take the period from the same paper as the pole. For fifteen others the period comes from an inversion of \textit{Gaia} photometry and the pole from a different paper. For five of these the pole comes from an AO model. To test the coupling we refitted each object of the shape sample over 81 periods within $\pm4P^2/T$ of the adopted one, where $T$ is the length of the DR4 data, and recorded the best solution with each sense of rotation. For 47 of the 91 objects the best period with the original sense was the adopted one. The axis of that solution moved by more than $5^\circ$ for 15 objects. The largest shift was $15^\circ$. The best overall solution moved by more than $5^\circ$ for 24 objects and by more than $20^\circ$ for two. A period error of this size thus moves the axis by a few degrees, but it changes the best sense of rotation for 17 of the 91 objects.

The period scan also shows how large a $\chi^2$ improvement a wrong period can produce. For about half of the objects, searching the periods with the original sense did not improve $\chi^2$ at all, and for 95\% the improvement was below 6. The largest improvement, 15, is for (4) Vesta, at a period $3P^2/T$ away from the one measured by \textit{Dawn}, so it is spurious. We therefore regard the sense of rotation as determined only where the scanned $\Delta\chi^2_{\rm opp}$ is at least 15. This holds for 31 of the 91 objects, against 51 at the fixed period. For Pallas the scan lowers $\Delta\chi^2_{\rm opp}$ from 651 to 135 and for Vesta from 14 to 12, so that the sense of Vesta is not determined; for Ceres it stays at 6. For three objects the best opposite-sense period lies at the edge of the scanned range. Table~\ref{tab:shapes} and the catalog give the scanned value.

The LCDB poles refer to right-handed rotation and therefore also give the sense. Among the objects of the shape sample whose axis lies within $30^\circ$ of the reference pole, four ((69) Hesperia, (153) Hilda, (334) Chicago and (595) Polyxena) have a reference that lists both senses of the same axis. For the remaining 74, our sense agrees with the reference for 67: for 27 of the 27 with a determined sense, 29 of the 34 with a scanned $\Delta\chi^2_{\rm opp}$ between 0 and 15, and 11 of the 13 with a negative value. Because most periods come from the same paper as the pole, this agreement is partly built in, and a negative scanned value does not mean that the opposite sense is correct.

\section{Results and discussion}\label{sec:results}

\subsection{The catalog}
The catalog lists the 1{,}301 asteroids with their fitted semi-axes, $D_{\rm eq}$ with formal and calibrated uncertainties, the diameter of the best-fitting sphere, the spin axis, the significance of the shape, $\Delta\chi^2_{\rm opp}$ and $\Delta\chi^2_{\rm mir}$, the period and its source, and the comparison quantities used here. Of the 1{,}301 objects, 448 have usable sizes, with $D_{\rm eq}$ between 41 and 921~km and a median of 89~km. For the others the diameter of the best-fitting sphere is a rougher but more robust estimate. The 91 objects of the shape sample are listed in Table~\ref{tab:shapes}. For the 1{,}184 objects without a significant shape we give the fitted axis ratios and spin axes for completeness; they should not be used.

\subsection{Elongated and binary bodies}
The three most elongated objects of the shape sample are a binary and two bilobed bodies. (90) Antiope, a nearly equal-mass binary whose components orbit each other in 16.5~h \citep{2007Icar..187..482D}, has $b/a=0.23\pm0.04$, and our axis is $4^\circ$ from the published pole. Its fitted long axis of 346~km, however, exceeds the full extent of the system. A support function of one ellipsoid does not describe two separate bodies, and the axes of resolved binaries are not physical dimensions. (216) Kleopatra has $b/a=0.33$, and the bilobed Jupiter Trojan (624) Hektor, which has a small satellite \citep{2014ApJ...783L..37M}, has $b/a=0.43$. The triple systems (87) Sylvia and (45) Eugenia are less elongated ($b/a=0.72$ and 0.77) but are among the most significant non-spherical detections, with $c/a$ of 0.55 and 0.50.

Eleven objects of the shape sample are among the 718 candidate binaries that \citet{2026arXiv261204628G} found in the DR4 astrometric residuals, a method first applied to \textit{Gaia} DR3 by \citet{2024A&A...688A..50L}. They include (10) Hygiea, (30) Urania, (80) Sappho and (532) Herculina. None of them is unusually elongated in our fits ($b/a=0.68$--0.96). A companion much smaller than the primary would hardly change the width of the image, so our fits cannot test these candidates. All of them have apparent diameters of 42.8~mas or more, the regime in which \citet{2026arXiv261204628G} caution that the astrometric wobble may instead be a photocenter offset of a single irregular body.

\subsection{Comparison with the \gdr\ spin solutions}\label{sec:dr4}
Against the \gdr\ photometric poles the median separation is $17.6^\circ$ (68 objects), compared with $8.8^\circ$ against the reference poles. DPAC flags seventeen of these 68 solutions as less reliable (nonzero \texttt{phot\_inversion\_flags}), including Melpomene, Thia, Ausonia and Alauda; for the 51 unflagged ones the median separation is $16^\circ$. Thirteen objects of the shape sample differ from DR4 by more than $40^\circ$. Twelve of them have a reference pole, and for ten of these our axis agrees with that pole to better than $20^\circ$. Examples are (41) Daphne, (63) Ausonia and (624) Hektor, which are 66, 65 and 46$^\circ$ from DR4 but within 2--9$^\circ$ of the reference poles. The DR4 poles of these three objects lie 21--23$^\circ$ from the mirror of our axis, so the $\lambda+180^\circ$ ambiguity does not explain the discrepancy, and our data disfavor the mirror region by $\Delta\chi^2$ of 67--306. For Ausonia and Hektor the reference pole is independent of \textit{Gaia}. For Daphne it comes from an adaptive-optics model, although the period we used is from an inversion of \textit{Gaia} DR2 photometry. In these three cases the DR4 solutions are probably incorrect (DPAC itself flags the solution of Ausonia). Table~\ref{tab:poleout} shows that the opposite also occurs: there the \textit{Gaia} photometric pole sometimes agrees with ours and the LCDB pole does not. The four objects of the shape sample that were fitted with the DR4 period lie 2, 11, 35 and 78$^\circ$ from the DR4 pole although the two solutions share the period; for objects without other data we cannot say which is right.

We found no pole in the LCDB or in \citet{2023A&A...675A..24D} for three objects of the shape sample: (141) Lumen, (356) Liguria and (702) Alauda. We did not search other databases. All of them were fitted with the DR4 period, and they are among the weakest detections in the shape sample, with $\Delta\chi^2$ of 28--44 and false-alarm probabilities of 0.0013--0.0017. The separations between our axes and their \gdr\ poles are $2^\circ$ for Lumen, $78^\circ$ for Liguria and $35^\circ$ for Alauda. For Liguria and Alauda, neither solution can be preferred on the present data. The sense of rotation is undetermined for all of them.

\subsection{Limitations}
Our widths are those of the convex hull, so the volumes of bilobed bodies and close binaries are overestimated (Kleopatra by 17\% in diameter). Below 0.5~pixel no direct sizes exist to calibrate against, and the uncertainties we quote there come from the scatter about thermal diameters, which have albedo-dependent offsets of their own (Section~\ref{sec:thermal}). Disks larger than about a pixel come out about 2\% small on average, with exceptions, and satellites inside the window (Pluto, possibly Kalliope) can widen the profile. We fixed the rotation period. A wrong period degrades the fit. A correct period that was derived together with a pole carries that pole's sense of rotation into our fit (Section~\ref{sec:poles}). The DPAC fit models the image as a Lommel--Seeliger sphere seen through a point-spread function for a solar-type spectrum, and the DR4 documentation cautions that the angular size describes the image rather than the body \citep{2026GDR4doc}; the albedo dependence of Section~\ref{sec:thermal} may be one consequence.

\newpage
\section{Conclusions}
Once calibrated, the angular sizes in \gdr\ can be used to measure asteroid sizes. Fitted with a rotating ellipsoid, they reproduce the SPHERE volume-equivalent diameters of 42 large main-belt asteroids with an rms scatter of 4.4\%; for the 33 of them with NEOWISE diameters the scatter is 4.6\%, against 8.0\% for NEOWISE. For the 91 well-resolved objects with significant shapes, the spin axes lie a median of $9^\circ$ from published poles. The sense of rotation is determined for 31 of them.

At smaller apparent sizes the ratio of our sizes to thermal diameters varies with albedo and apparent magnitude. Whether the cause lies in the \textit{Gaia} image model or in the thermal models cannot be decided with the present data. Occultation diameters of a few tens of dark and bright asteroids with apparent radii of 0.25--0.4~pixel would decide between the two.

The catalog gives 96 diameters with calibrated uncertainties of 5\% or less, 57 of them for asteroids without a SPHERE diameter. Combined with the masses that \gdr\ provides for many large asteroids \citep{2026arXiv261204628G}, these sizes give densities with an uncertainty of about 15\% from the size alone. \textit{Gaia} DR5 will cover 10.5 years instead of 5.5, with about twice as many transits per object, which should extend usable shapes to smaller apparent sizes.

\section*{Acknowledgments}
AI-based tools (Anthropic's Claude) were used to assist with code development, data analysis and editing of the text. The author designed the study, checked the analysis and results, and takes full responsibility for the content.
This work has made use of data from the European Space Agency (ESA) mission \textit{Gaia} (\url{https://www.cosmos.esa.int/gaia}), processed by the \textit{Gaia} Data Processing and Analysis Consortium (DPAC, \url{https://www.cosmos.esa.int/web/gaia/dpac/consortium}). Funding for the DPAC has been provided by national institutions, in particular the institutions participating in the \textit{Gaia} Multilateral Agreement. This research has made use of NASA's Astrophysics Data System, the VizieR catalog access tool (CDS, Strasbourg), and the Asteroid Lightcurve Database.

\section*{Data availability}
All inputs are public: \gdr\ from the ESA \textit{Gaia} archive, the VizieR catalogs J/A+A/654/A56, J/ApJ/741/68, J/PASJ/63/1117 and J/A+A/675/A24, and the LCDB. The analysis code, the per-transit data products and the catalog (\texttt{gaia\_dr4\_angular\_size\_shapes.csv}), with a description of its columns, are available at \url{https://github.com/sehajchawla/gaia-dr4-asteroid-shapes} and archived on Zenodo (\href{https://doi.org/10.5281/zenodo.25394753}{doi:10.5281/zenodo.25394753}).

\software{NumPy, SciPy, pandas, Matplotlib}

\clearpage
\startlongtable
\begin{deluxetable*}{lcccccccccccc}
\tablecaption{Asteroids of the shape sample (\texttt{shape\_ok}).\label{tab:shapes}}
\tabletypesize{\scriptsize}
\tablehead{\colhead{Asteroid} & \colhead{$P$ (h)} & \colhead{$N$} & \colhead{$\rho_{\rm med}$ (px)} & \colhead{$D_{\rm eq}$ (km)} & \colhead{$b/a$} & \colhead{$c/a$} & \colhead{$\lambda$} & \colhead{$\beta$} & \colhead{$\Delta\chi^2$} & \colhead{$\Delta\chi^2_{\rm opp}$} & \colhead{SPHERE} & \colhead{Sep.}}
\startdata
\input{tab_shapes.tex}
\enddata
\tablecomments{$P$: period from the LCDB, or from \gdr\ where marked $^G$. $D_{\rm eq}$ with its calibrated uncertainty. Uncertainties of $b/a$ and $c/a$ are formal, with a minimum of 0.01; $^\dagger$: $c/b$ at its upper bound ($b=c$). $(\lambda,\beta)$: ecliptic spin axis in degrees for right-handed rotation. The median formal uncertainties are $5^\circ$ in $\lambda\cos\beta$ and $6^\circ$ in $\beta$; the injections give typical errors of 4--$7^\circ$ for the axis. $\Delta\chi^2$: sphere minus ellipsoid. $\Delta\chi^2_{\rm opp}$: excess of the best opposite-sense solution after the period scan (Section~\ref{sec:poles}). The sense of rotation is determined only where the value is at least 15; small negative values occur when a period error favors the opposite sense and do not indicate that it is correct. SPHERE: diameter from Vernazza et al.\ (2021). Sep.: separation in degrees from the LCDB reference pole, or from \v{D}urech \& Hanu\v{s} (2023) where marked $^D$. $^b$: \gdr\ astrometric binary candidate. Semi-axes, false-alarm probabilities and the remaining quantities are given in the machine-readable catalog.}
\end{deluxetable*}

\bibliography{refs}{}
\bibliographystyle{aasjournal}

\end{document}

%% file: tab_moons.tex
Ariel & 29 & 29 & 0.67 & 20.0 & 575$\pm$5 & 578.9 & T88 & 0.993 \\
Umbriel & 40 & 40 & 0.69 & 20.0 & 586$\pm$5 & 584.7 & T88 & 1.002 \\
Titania & 44 & 44 & 0.91 & 20.1 & 773$\pm$2 & 788.9 & T88 & 0.980 \\
Oberon & 44 & 44 & 0.87 & 20.0 & 745$\pm$2 & 761.4 & T88 & 0.979 \\
Iapetus & 83 & 83 & 1.82 & 9.4 & 769$\pm$7 & 734.5 & T10 & 1.047 \\
Himalia & 37 & 28 & 0.34 & 5.3 & 72$\pm$4 & 67.0 & P03 & 1.077 \\
Hyperion & 86 & 85 & 0.39 & 9.4 & 160$\pm$4 & 135.0 & T10 & 1.184 \\
Phoebe & 83 & 16 & 0.27 & 9.4 & 109$\pm$6 & 106.5 & T10 & 1.019 \\
Enceladus & 6 & 6 & 1.14 & 9.6 & 504$\pm$69 & 252.1 & T10 & 2.001 \\
Miranda & 8 & 8 & 0.66 & 19.7 & 568$\pm$65 & 235.8 & T88 & 2.407 \\

%% file: tab_inject.tex
$<0.25$ & 650 & 0.07 & 0.02 & 13 & 0.21 & 0.26 & 24\% & $-10$\% \\
0.25--0.35 & 359 & 0.28 & 0.06 & 11 & 0.10 & 0.17 & 21\% & $-3$\% \\
0.35--0.5 & 161 & 0.79 & 0.20 & 7 & 0.05 & 0.10 & 12\% & $0$\% \\
$\ge0.5$ & 131 & 0.99 & 0.69 & 4 & 0.04 & 0.07 & 6\% & $-1$\% \\

%% file: tab_poleout.tex
(32) Pomona & 0.42 & 40 & Kaasalainen 2002a & 78 & 27 & 15 & 19 & 30 & D23, DR4 agree; nearer mirror of ref. \\
(88) Thisbe & 0.84 & 58 & Vernazza 2021 & 38 & 43 & -- & -- & 55 & AO-based ref.; unexplained \\
(95) Arethusa & 0.45 & 196 & Hanu\v{s} 2016a & 33 & 75 & 11 & 13 & 196 & D23, DR4 agree \\
(104) Klymene & 0.53 & 66 & Hanu\v{s} 2016a & 79 & 73 & -- & 14 & 58 & DR4 agrees \\
(191) Kolga & 0.40 & 51 & \v{D}urech 2019 & 39 & 45 & -- & 19 & 45 & ref. is Gaia DR2; DR4 agrees \\
(201) Penelope & 0.45 & 38 & Hanu\v{s} 2013b & 30 & 59 & -- & 36 & 36 & no other solution agrees \\
(238) Hypatia & 0.65 & 49 & De Angelis 1995a & 41 & 34 & -- & 21 & 49 & Gaia DR2 (\v{D}urech 2019) agrees \\
(349) Dembowska & 0.67 & 72 & Hanu\v{s} 2013b & 61 & 26 & 24 & -- & 45 & nearer mirror of ref. \\

%% file: tab_shapes.tex
(1) Ceres & 9.0742 & 45 & 3.22 & 921$\pm$20 & 0.98$\pm$0.01 & 0.92$\pm$0.01 & 4 & +78 & 421 & 6 & 939 & 5 \\
(2) Pallas & 7.8132 & 71 & 2.16 & 517$\pm$11 & 0.92$\pm$0.01 & 0.86$\pm$0.01 & 43 & -19 & 955 & 135 & 511 & 4 \\
(3) Juno & 7.2095 & 82 & 1.83 & 253$\pm$6 & 0.85$\pm$0.01 & 0.78$\pm$0.02 & 109 & +21 & 243 & 66 & 254 & 5 \\
(4) Vesta & 5.3421 & 39 & 2.61 & 512$\pm$12 & 0.95$\pm$0.01 & 0.79$\pm$0.01 & 335 & +54 & 808 & 12 & 523 & 5 \\
(6) Hebe & 7.2745 & 38 & 0.98 & 197$\pm$6 & 0.90$\pm$0.03 & 0.71$\pm$0.03 & 336 & +43 & 87 & 1 & 195 & 8 \\
(7) Iris & 7.1388 & 42 & 1.06 & 207$\pm$6 & 0.85$\pm$0.01 & 0.60$\pm$0.03 & 22 & +25 & 605 & 109 & 199 & 2 \\
(9) Metis & 5.0792 & 67 & 0.85 & 175$\pm$7 & 0.81$\pm$0.02 & 0.58$\pm$0.05 & 180 & +26 & 133 & 30 & 173 & 4 \\
(10) Hygiea$^b$ & 13.8256 & 50 & 1.65 & 424$\pm$10 & 0.96$\pm$0.01 & 0.93$\pm$0.02 & 318 & -6 & 54 & 20 & 433 & 26 \\
(12) Victoria & 8.6603 & 37 & 0.65 & 117$\pm$5 & 0.76$\pm$0.04 & 0.57$\pm$0.06 & 353 & +31 & 94 & 10 & 116 & 5 \\
(13) Egeria & 7.0467 & 33 & 0.91 & 206$\pm$5 & 0.81$\pm$0.02 & 0.77$\pm$0.03 & 37 & +24 & 110 & 5 & 202 & 7 \\
(15) Eunomia & 6.0828 & 47 & 1.14 & 269$\pm$6 & 0.72$\pm$0.01 & 0.67$\pm$0.01 & 356 & -68 & 822 & 179 & 270 & 2 \\
(16) Psyche & 4.1959 & 49 & 0.98 & 235$\pm$6 & 0.86$\pm$0.02 & 0.75$\pm$0.05 & 42 & -7 & 56 & 22 & 223 & 7 \\
(18) Melpomene & 11.5703 & 57 & 0.73 & 143$\pm$3 & 0.81$\pm$0.02 & 0.81$^\dagger$ & 8 & +14 & 142 & 64 & 141 & 7 \\
(19) Fortuna & 7.4432 & 48 & 1.02 & 206$\pm$5 & 0.82$\pm$0.03 & 0.77$\pm$0.02 & 92 & +52 & 112 & 14 & 211 & 10 \\
(21) Lutetia & 8.1683 & 65 & 0.50 & 105$\pm$3 & 0.73$\pm$0.04 & 0.73$^\dagger$ & 32 & -17 & 55 & 5 & 98 & 22 \\
(22) Kalliope & 4.1482 & 46 & 0.80 & 161$\pm$9 & 0.65$\pm$0.04 & 0.54$\pm$0.11 & 204 & +4 & 65 & 34 & 150 & 9 \\
(23) Thalia & 12.3124 & 45 & 0.50 & 110$\pm$4 & 0.87$\pm$0.09 & 0.67$\pm$0.06 & 345 & -62 & 28 & -7 & -- & 11 \\
(24) Themis & 8.3742 & 82 & 0.70 & 199$\pm$5 & 0.93$\pm$0.04 & 0.74$\pm$0.02 & 343 & -73 & 96 & 0 & 208 & 5 \\
(27) Euterpe & 10.4019 & 44 & 0.60 & 109$\pm$5 & 0.85$\pm$0.04 & 0.65$\pm$0.09 & 74 & +21 & 32 & -2 & -- & 24 \\
(29) Amphitrite & 5.3901 & 83 & 0.82 & 200$\pm$6 & 0.91$\pm$0.02 & 0.72$\pm$0.04 & 313 & -19 & 70 & 10 & 204 & 13 \\
(30) Urania$^b$ & 13.6872 & 56 & 0.63 & 96$\pm$5 & 0.77$\pm$0.04 & 0.68$\pm$0.10 & 102 & +22 & 42 & 15 & 88 & 5 \\
(31) Euphrosyne & 5.5296 & 31 & 0.97 & 262$\pm$6 & 0.94$\pm$0.02 & 0.84$\pm$0.02 & 62 & +59 & 73 & 4 & 268 & 17 \\
(32) Pomona & 9.4477 & 55 & 0.42 & 88$\pm$7 & 0.70$\pm$0.07 & 0.61$\pm$0.06 & 120 & +40 & 40 & 9 & -- & 78 \\
(41) Daphne & 5.9880 & 78 & 0.77 & 190$\pm$5 & 0.79$\pm$0.02 & 0.63$\pm$0.03 & 202 & -34 & 278 & 107 & 187 & 3 \\
(45) Eugenia & 5.6992 & 42 & 0.89 & 180$\pm$7 & 0.77$\pm$0.02 & 0.50$\pm$0.04 & 126 & -32 & 367 & 70 & 188 & 4 \\
(48) Doris & 11.8901 & 71 & 0.73 & 215$\pm$7 & 0.81$\pm$0.05 & 0.66$\pm$0.04 & 295 & +62 & 47 & 1 & 215 & 11 \\
(51) Nemausa & 7.7848 & 56 & 0.71 & 144$\pm$5 & 0.94$\pm$0.06 & 0.73$\pm$0.04 & 346 & +57 & 39 & 1 & 150 & 9 \\
(52) Europa & 5.6300 & 101 & 1.28 & 313$\pm$9 & 0.88$\pm$0.02 & 0.64$\pm$0.03 & 255 & +34 & 314 & 21 & 319 & 6 \\
(54) Alexandra & 7.0226 & 71 & 0.62 & 147$\pm$5 & 0.79$\pm$0.03 & 0.71$\pm$0.06 & 146 & +14 & 58 & -4 & -- & 9 \\
(59) Elpis & 13.6741 & 70 & 0.66 & 156$\pm$5 & 0.83$\pm$0.04 & 0.67$\pm$0.03 & 309 & -40 & 76 & 14 & -- & 5$^D$ \\
(63) Ausonia & 9.2976 & 34 & 0.57 & 100$\pm$6 & 0.60$\pm$0.06 & 0.45$\pm$0.09 & 128 & -21 & 89 & 20 & 93 & 9 \\
(65) Cybele & 6.0814 & 40 & 0.87 & 260$\pm$7 & 0.97$\pm$0.02 & 0.69$\pm$0.03 & 26 & +21 & 157 & -3 & -- & 18 \\
(69) Hesperia$^b$ & 5.6553 & 53 & 0.64 & 122$\pm$7 & 0.86$\pm$0.04 & 0.58$\pm$0.11 & 241 & +16 & 33 & 4 & -- & 9 \\
(71) Niobe & 35.8521 & 39 & 0.41 & 98$\pm$7 & 0.62$\pm$0.08 & 0.57$\pm$0.06 & 105 & -42 & 37 & 5 & -- & 16 \\
(76) Freia & 9.9731 & 39 & 0.59 & 159$\pm$7 & 0.82$\pm$0.04 & 0.71$\pm$0.08 & 325 & +20 & 36 & 8 & -- & 6 \\
(80) Sappho$^b$ & 14.0309 & 68 & 0.36 & 73$\pm$7 & 0.68$\pm$0.04 & 0.61$\pm$0.12 & 201 & -15 & 56 & 27 & -- & 8 \\
(87) Sylvia & 5.1836 & 98 & 0.97 & 272$\pm$6 & 0.72$\pm$0.02 & 0.55$\pm$0.01 & 74 & +63 & 1124 & 170 & 274 & 2 \\
(88) Thisbe & 6.0413 & 36 & 0.84 & 210$\pm$5 & 0.88$\pm$0.03 & 0.82$\pm$0.03 & 73 & +58 & 58 & -3 & 218 & 38 \\
(90) Antiope & 16.5050 & 36 & 0.46 & 131$\pm$10 & 0.23$\pm$0.04 & 0.23$^\dagger$ & 198 & +36 & 146 & 70 & -- & 4 \\
(93) Minerva & 5.9818 & 52 & 0.66 & 159$\pm$7 & 0.90$\pm$0.04 & 0.66$\pm$0.07 & 26 & +21 & 46 & 5 & -- & 6 \\
(95) Arethusa$^b$ & 8.7022 & 92 & 0.45 & 149$\pm$10 & 0.73$\pm$0.03 & 0.59$\pm$0.02 & 146 & +49 & 196 & 17 & -- & 33 \\
(104) Klymene & 8.9806 & 74 & 0.53 & 137$\pm$5 & 0.77$\pm$0.07 & 0.56$\pm$0.04 & 340 & +71 & 66 & -1 & -- & 79 \\
(107) Camilla & 4.8439 & 55 & 0.82 & 240$\pm$6 & 0.68$\pm$0.02 & 0.47$\pm$0.02 & 75 & +54 & 483 & 80 & -- & 1 \\
(117) Lomia & 9.1242 & 45 & 0.60 & 156$\pm$6 & 0.83$\pm$0.05 & 0.62$\pm$0.04 & 320 & -51 & 59 & 1 & -- & 13 \\
(120) Lachesis & 46.5508 & 60 & 0.68 & 162$\pm$5 & 0.93$\pm$0.04 & 0.76$\pm$0.04 & 92 & +54 & 41 & -1 & -- & 6 \\
(121) Hermione & 5.5509 & 51 & 0.70 & 193$\pm$7 & 0.66$\pm$0.02 & 0.52$\pm$0.05 & 355 & +14 & 448 & 144 & -- & 7 \\
(130) Elektra & 5.2247 & 44 & 0.66 & 201$\pm$5 & 0.74$\pm$0.04 & 0.53$\pm$0.02 & 69 & -89 & 218 & 33 & 199 & 0 \\
(141) Lumen & 19.8819$^G$ & 66 & 0.47 & 129$\pm$9 & 0.85$\pm$0.07 & 0.64$\pm$0.04 & 265 & -71 & 44 & 2 & -- & -- \\
(144) Vibilia$^b$ & 13.8252 & 58 & 0.55 & 142$\pm$5 & 0.88$\pm$0.06 & 0.73$\pm$0.03 & 269 & +62 & 51 & -7 & -- & 10 \\
(146) Lucina$^b$ & 18.5539 & 93 & 0.56 & 125$\pm$4 & 0.79$\pm$0.06 & 0.78$\pm$0.04 & 299 & -56 & 27 & 5 & -- & 16 \\
(147) Protogeneia & 7.8523 & 40 & 0.51 & 114$\pm$6 & 0.54$\pm$0.04 & 0.54$^\dagger$ & 275 & +16 & 106 & 41 & -- & 5 \\
(153) Hilda & 5.9585 & 55 & 0.58 & 180$\pm$5 & 0.80$\pm$0.02 & 0.64$\pm$0.05 & 340 & -9 & 110 & 32 & -- & 9 \\
(156) Xanthippe & 22.1157 & 68 & 0.48 & 102$\pm$9 & 0.80$\pm$0.05 & 0.62$\pm$0.09 & 179 & +21 & 41 & 13 & -- & 21 \\
(159) Aemilia$^b$ & 24.4787 & 79 & 0.49 & 134$\pm$10 & 0.83$\pm$0.07 & 0.66$\pm$0.04 & 133 & +70 & 37 & -1 & -- & 3 \\
(165) Loreley & 7.2244 & 104 & 0.62 & 173$\pm$5 & 0.92$\pm$0.02 & 0.75$\pm$0.02 & 181 & +34 & 105 & 2 & -- & 4 \\
(187) Lamberta & 10.6670 & 69 & 0.60 & 135$\pm$4 & 0.68$\pm$0.07 & 0.68$^\dagger$ & 105 & -78 & 42 & 7 & 141 & 2 \\
(191) Kolga & 17.6039 & 57 & 0.40 & 109$\pm$8 & 0.83$\pm$0.09 & 0.52$\pm$0.06 & 219 & -67 & 51 & 3 & -- & 39 \\
(196) Philomela & 8.3328 & 34 & 0.57 & 147$\pm$6 & 0.77$\pm$0.05 & 0.66$\pm$0.06 & 285 & -35 & 42 & -6 & -- & 15 \\
(201) Penelope & 3.7475 & 50 & 0.45 & 81$\pm$8 & 0.64$\pm$0.08 & 0.46$\pm$0.08 & 97 & -43 & 38 & 3 & -- & 30 \\
(209) Dido & 5.7356 & 66 & 0.59 & 129$\pm$10 & 0.84$\pm$0.03 & 0.43$\pm$0.09 & 44 & -25 & 119 & 10 & -- & 12 \\
(216) Kleopatra & 5.3853 & 41 & 0.84 & 138$\pm$6 & 0.33$\pm$0.02 & 0.27$\pm$0.03 & 74 & +21 & 1245 & 415 & 118 & 1 \\
(238) Hypatia & 8.8727 & 81 & 0.65 & 145$\pm$5 & 0.96$\pm$0.03 & 0.73$\pm$0.04 & 280 & +39 & 49 & -1 & -- & 41 \\
(247) Eukrate$^b$ & 12.0948 & 107 & 0.57 & 138$\pm$5 & 0.77$\pm$0.03 & 0.69$\pm$0.06 & 102 & -15 & 73 & 11 & -- & 7 \\
(250) Bettina & 5.0544 & 56 & 0.45 & 102$\pm$11 & 0.70$\pm$0.05 & 0.49$\pm$0.15 & 107 & +13 & 40 & 20 & -- & 7 \\
(283) Emma & 6.8952 & 38 & 0.62 & 137$\pm$6 & 0.64$\pm$0.05 & 0.64$^\dagger$ & 250 & +6 & 40 & 8 & -- & 18 \\
(308) Polyxo$^b$ & 12.0296 & 67 & 0.71 & 124$\pm$7 & 0.86$\pm$0.04 & 0.65$\pm$0.07 & 297 & +31 & 46 & 0 & -- & 8 \\
(334) Chicago & 7.3601 & 55 & 0.54 & 175$\pm$5 & 0.70$\pm$0.03 & 0.61$\pm$0.03 & 14 & +31 & 224 & 26 & -- & 15 \\
(349) Dembowska & 4.7012 & 57 & 0.67 & 158$\pm$5 & 0.76$\pm$0.04 & 0.71$\pm$0.04 & 130 & +42 & 72 & 28 & -- & 61 \\
(356) Liguria & 31.7062$^G$ & 43 & 0.61 & 119$\pm$5 & 0.77$\pm$0.07 & 0.66$\pm$0.05 & 215 & -42 & 32 & -7 & -- & -- \\
(360) Carlova & 6.1896 & 46 & 0.47 & 127$\pm$9 & 0.69$\pm$0.07 & 0.59$\pm$0.04 & 345 & +59 & 71 & 5 & -- & 6 \\
(372) Palma & 8.5796 & 50 & 0.77 & 180$\pm$5 & 0.91$\pm$0.03 & 0.73$\pm$0.06 & 60 & +32 & 75 & 3 & -- & 23 \\
(405) Thia & 9.9650 & 34 & 0.56 & 116$\pm$5 & 0.68$\pm$0.07 & 0.45$\pm$0.05 & 349 & +59 & 102 & -10 & -- & 18 \\
(409) Aspasia & 9.0214 & 35 & 0.74 & 171$\pm$6 & 0.88$\pm$0.04 & 0.72$\pm$0.04 & 201 & -39 & 38 & 3 & -- & 16 \\
(423) Diotima & 4.7754 & 58 & 0.88 & 194$\pm$7 & 0.87$\pm$0.02 & 0.53$\pm$0.06 & 343 & +4 & 164 & 47 & -- & 8 \\
(444) Gyptis & 6.2152 & 46 & 0.63 & 150$\pm$8 & 0.84$\pm$0.06 & 0.62$\pm$0.06 & 243 & +46 & 28 & 3 & -- & 10 \\
(451) Patientia & 9.7412 & 45 & 0.90 & 240$\pm$6 & 0.96$\pm$0.02 & 0.86$\pm$0.02 & 347 & -41 & 40 & -1 & -- & 16 \\
(471) Papagena & 7.1152 & 53 & 0.51 & 144$\pm$5 & 0.85$\pm$0.05 & 0.58$\pm$0.04 & 237 & +64 & 61 & 2 & -- & 7 \\
(489) Comacina & 9.0232 & 74 & 0.51 & 111$\pm$10 & 0.75$\pm$0.03 & 0.52$\pm$0.13 & 102 & -21 & 64 & 35 & -- & 25 \\
(490) Veritas & 7.9281 & 68 & 0.44 & 119$\pm$9 & 0.74$\pm$0.07 & 0.67$\pm$0.04 & 58 & +55 & 36 & -2 & -- & 21 \\
(511) Davida & 5.1294 & 77 & 1.05 & 293$\pm$7 & 0.80$\pm$0.01 & 0.69$\pm$0.02 & 298 & +25 & 624 & 214 & 298 & 2 \\
(532) Herculina$^b$ & 9.4049 & 61 & 0.88 & 193$\pm$6 & 0.80$\pm$0.02 & 0.68$\pm$0.05 & 94 & +9 & 116 & 48 & -- & 9 \\
(567) Eleutheria & 7.7174 & 53 & 0.38 & 81$\pm$9 & 0.68$\pm$0.07 & 0.44$\pm$0.10 & 338 & +30 & 44 & 12 & -- & 18 \\
(595) Polyxena & 11.7942 & 48 & 0.42 & 95$\pm$10 & 0.73$\pm$0.07 & 0.45$\pm$0.11 & 52 & +29 & 36 & 6 & -- & 24 \\
(624) Hektor & 6.9205 & 68 & 0.51 & 199$\pm$7 & 0.43$\pm$0.02 & 0.36$\pm$0.03 & 330 & -30 & 612 & 232 & -- & 2 \\
(626) Notburga & 19.3913 & 61 & 0.43 & 75$\pm$9 & 0.73$\pm$0.08 & 0.40$\pm$0.12 & 308 & -30 & 45 & 2 & -- & 17 \\
(690) Wratislavia & 8.6180 & 56 & 0.51 & 131$\pm$6 & 0.84$\pm$0.04 & 0.59$\pm$0.06 & 10 & +32 & 71 & 10 & -- & 15 \\
(702) Alauda & 16.7049$^G$ & 83 & 0.81 & 197$\pm$5 & 0.86$\pm$0.04 & 0.86$^\dagger$ & 339 & -62 & 28 & 5 & -- & -- \\
(704) Interamnia & 8.7123 & 65 & 1.06 & 328$\pm$7 & 0.97$\pm$0.01 & 0.84$\pm$0.01 & 84 & +61 & 273 & -1 & 332 & 2 \\
(747) Winchester & 9.4148 & 63 & 0.61 & 176$\pm$5 & 0.85$\pm$0.06 & 0.71$\pm$0.04 & 304 & -66 & 40 & 3 & -- & 6 \\
(762) Pulcova & 5.8398 & 47 & 0.54 & 136$\pm$7 & 0.86$\pm$0.06 & 0.62$\pm$0.09 & 185 & -27 & 39 & 2 & -- & 18 \\
(786) Bredichina & 29.8496$^G$ & 61 & 0.38 & 87$\pm$10 & 0.71$\pm$0.06 & 0.46$\pm$0.14 & 69 & -19 & 45 & 10 & -- & 7$^D$ \\

%% file: main.bbl
\begin{thebibliography}{}
\expandafter\ifx\csname natexlab\endcsname\relax\def\natexlab#1{#1}\fi
\providecommand{\url}[1]{\href{#1}{#1}}
\providecommand{\dodoi}[1]{doi:~\href{http://doi.org/#1}{\nolinkurl{#1}}}
\providecommand{\doeprint}[1]{\href{http://ascl.net/#1}{\nolinkurl{http://ascl.net/#1}}}
\providecommand{\doarXiv}[1]{\href{https://arxiv.org/abs/#1}{\nolinkurl{https://arxiv.org/abs/#1}}}

\bibitem[{{Braga-Ribas} {et~al.}(2013){Braga-Ribas}, {Sicardy}, {Ortiz},
  {Lellouch}, {Tancredi}, {Lecacheux}, {Vieira-Martins}, {Camargo}, {Assafin},
  {Behrend}, {Vachier}, {Colas}, {Morales}, {Maury}, {Emilio}, {Amorim},
  {Unda-Sanzana}, {Roland}, {Bruzzone}, {Almeida}, {Rodrigues}, {Jacques},
  {Gil-Hutton}, {Vanzi}, {Milone}, {Schoenell}, {Salvo}, {Almenares}, {Jehin},
  {Manfroid}, {Sposetti}, {Tanga}, {Klotz}, {Frappa}, {Cacella}, {Colque},
  {Neves}, {Alvarez}, {Gillon}, {Pimentel}, {Giacchini}, {Roques}, {Widemann},
  {Magalh{\~a}es}, {Thirouin}, {Duffard}, {Leiva}, {Toledo}, {Capeche},
  {Beisker}, {Pollock}, {Cede{\~n}o Monta{\~n}a}, {Ivarsen}, {Reichart},
  {Haislip}, \& {Lacluyze}}]{2013ApJ...773...26B}
{Braga-Ribas}, F., {Sicardy}, B., {Ortiz}, J.~L., {et~al.} 2013, \apj, 773, 26,
  \dodoi{10.1088/0004-637X/773/1/26}

\bibitem[{{Carry}(2012)}]{2012P&SS...73...98C}
{Carry}, B. 2012, \planss, 73, 98, \dodoi{10.1016/j.pss.2012.03.009}

\bibitem[{{Cellino} {et~al.}(2026){Cellino}, {Galluccio}, {Muinonen}, {Tanga},
  {Dell'Oro}, {De Angeli}, {Pauwels}, {Penttila}, {Roux}, {Barbier}, {Fouron},
  \& {Polidoro}}]{2026arXiv261205482C}
{Cellino}, A., {Galluccio}, L., {Muinonen}, K., {et~al.} 2026, arXiv e-prints,
  arXiv:2612.05482, \dodoi{10.48550/arXiv.2612.05482}

\bibitem[{{Dell'Oro}(2026)}]{2026GDR4doc}
{Dell'Oro}, A. 2026, {Solar System Objects: Signal processing at CCD level
  (Sect. 12.3.2) and Quality of the angular size estimation (Sect. 12.4.1.2)},
  in Gaia Data Release 4 Documentation, release 1.0, European Space Agency.
\newblock \url{https://gea.esac.esa.int/archive/documentation/GDR4/}

\bibitem[{{dell'Oro} \& {Cellino}(2005)}]{2005ESASP.576..289D}
{dell'Oro}, A., \& {Cellino}, A. 2005, in ESA Special Publication, Vol. 576,
  The Three-Dimensional Universe with Gaia, ed. C.~{Turon}, K.~S. {O'Flaherty},
  \& M.~A.~C. {Perryman}, 289

\bibitem[{{Dell'Oro} \& {Cellino}(2006)}]{2006AdSpR..38.1961D}
{Dell'Oro}, A., \& {Cellino}, A. 2006, Advances in Space Research, 38, 1961,
  \dodoi{10.1016/j.asr.2005.10.016}

\bibitem[{{Descamps} {et~al.}(2007){Descamps}, {Marchis}, {Michalowski},
  {Vachier}, {Colas}, {Berthier}, {Assafin}, {Dunckel}, {Polinska}, {Pych},
  {Hestroffer}, {Miller}, {Vieira-Martins}, {Birlan}, {Teng-Chuen-Yu},
  {Peyrot}, {Payet}, {Dorseuil}, {L{\'e}onie}, \&
  {Dijoux}}]{2007Icar..187..482D}
{Descamps}, P., {Marchis}, F., {Michalowski}, T., {et~al.} 2007, \icarus, 187,
  482, \dodoi{10.1016/j.icarus.2006.10.030}

\bibitem[{{Fornasier} {et~al.}(2013){Fornasier}, {Lellouch}, {M{\"u}ller},
  {Santos-Sanz}, {Panuzzo}, {Kiss}, {Lim}, {Mommert}, {Bockel{\'e}e-Morvan},
  {Vilenius}, {Stansberry}, {Tozzi}, {Mottola}, {Delsanti}, {Crovisier},
  {Duffard}, {Henry}, {Lacerda}, {Barucci}, \& {Gicquel}}]{2013A&A...555A..15F}
{Fornasier}, S., {Lellouch}, E., {M{\"u}ller}, T., {et~al.} 2013, \aap, 555,
  A15, \dodoi{10.1051/0004-6361/201321329}

\bibitem[{{Gaia Collaboration} {et~al.}(2016){Gaia Collaboration}, {Prusti},
  {de Bruijne}, {Brown}, {Vallenari}, {Babusiaux}, {Bailer-Jones}, {Bastian},
  {Biermann}, {Evans}, {Eyer}, {Jansen}, {Jordi}, {Klioner}, {Lammers},
  {Lindegren}, {Luri}, {Mignard}, {Milligan}, {Panem}, {Poinsignon},
  {Pourbaix}, {Randich}, {Sarri}, {Sartoretti}, {Siddiqui}, {Soubiran},
  {Valette}, {van Leeuwen}, {Walton}, {Aerts}, {Arenou}, {Cropper}, {Drimmel},
  {H{\o}g}, {Katz}, {Lattanzi}, {O'Mullane}, {Grebel}, {Holland}, {Huc},
  {Passot}, {Bramante}, {Cacciari}, {Casta{\~n}eda}, {Chaoul}, {Cheek}, {De
  Angeli}, {Fabricius}, {Guerra}, {Hern{\'a}ndez}, {Jean-Antoine-Piccolo},
  {Masana}, {Messineo}, {Mowlavi}, {Nienartowicz}, {Ord{\'o}{\~n}ez-Blanco},
  {Panuzzo}, {Portell}, {Richards}, {Riello}, {Seabroke}, {Tanga},
  {Th{\'e}venin}, {Torra}, {Els}, {Gracia-Abril}, {Comoretto},
  {Garcia-Reinaldos}, {Lock}, {Mercier}, {Altmann}, {Andrae}, {Astraatmadja},
  {Bellas-Velidis}, {Benson}, {Berthier}, {Blomme}, {Busso}, {Carry},
  {Cellino}, {Clementini}, {Cowell}, {Creevey}, {Cuypers}, {Davidson}, {De
  Ridder}, {de Torres}, {Delchambre}, {Dell'Oro}, {Ducourant}, {Fr{\'e}mat},
  {Garc{\'\i}a-Torres}, {Gosset}, {Halbwachs}, {Hambly}, {Harrison}, {Hauser},
  {Hestroffer}, {Hodgkin}, {Huckle}, {Hutton}, {Jasniewicz}, {Jordan},
  {Kontizas}, {Korn}, {Lanzafame}, {Manteiga}, {Moitinho}, {Muinonen},
  {Osinde}, {Pancino}, {Pauwels}, {Petit}, {Recio-Blanco}, {Robin}, {Sarro},
  {Siopis}, {Smith}, {Smith}, {Sozzetti}, {Thuillot}, {van Reeven}, {Viala},
  {Abbas}, {Abreu Aramburu}, {Accart}, {Aguado}, {Allan}, {Allasia},
  {Altavilla}, {{\'A}lvarez}, {Alves}, {Anderson}, {Andrei}, {Anglada Varela},
  {Antiche}, {Antoja}, {Ant{\'o}n}, {Arcay}, {Atzei}, {Ayache}, {Bach},
  {Baker}, {Balaguer-N{\'u}{\~n}ez}, {Barache}, {Barata}, {Barbier}, {Barblan},
  {Baroni}, {Barrado y Navascu{\'e}s}, {Barros}, {Barstow}, {Becciani},
  {Bellazzini}, {Bellei}, {Bello Garc{\'\i}a}, {Belokurov}, {Bendjoya},
  {Berihuete}, {Bianchi}, {Bienaym{\'e}}, {Billebaud}, {Blagorodnova},
  {Blanco-Cuaresma}, {Boch}, {Bombrun}, {Borrachero}, {Bouquillon}, {Bourda},
  {Bouy}, {Bragaglia}, {Breddels}, {Brouillet}, {Br{\"u}semeister},
  {Bucciarelli}, {Budnik}, {Burgess}, {Burgon}, {Burlacu}, {Busonero}, {Buzzi},
  {Caffau}, {Cambras}, {Campbell}, {Cancelliere}, {Cantat-Gaudin}, {Carlucci},
  {Carrasco}, {Castellani}, {Charlot}, {Charnas}, {Charvet}, {Chassat},
  {Chiavassa}, {Clotet}, {Cocozza}, {Collins}, {Collins}, \&
  {Costigan}}]{2016A&A...595A...1G}
{Gaia Collaboration}, {Prusti}, T., {de Bruijne}, J.~H.~J., {et~al.} 2016,
  \aap, 595, A1, \dodoi{10.1051/0004-6361/201629272}

\bibitem[{{Gaia Collaboration} {et~al.}(2018){Gaia Collaboration}, {Spoto},
  {Tanga}, {Mignard}, {Berthier}, {Carry}, {Cellino}, {Dell'Oro}, {Hestroffer},
  {Muinonen}, {Pauwels}, {Petit}, {David}, {De Angeli}, {Delbo},
  {Fr{\'e}zouls}, {Galluccio}, {Granvik}, {Guiraud}, {Hern{\'a}ndez},
  {Ord{\'e}novic}, {Portell}, {Poujoulet}, {Thuillot}, {Walmsley}, {Brown},
  {Vallenari}, {Prusti}, {de Bruijne}, {Babusiaux}, {Bailer-Jones}, {Biermann},
  {Evans}, {Eyer}, {Jansen}, {Jordi}, {Klioner}, {Lammers}, {Lindegren},
  {Luri}, {Panem}, {Pourbaix}, {Randich}, {Sartoretti}, {Siddiqui}, {Soubiran},
  {van Leeuwen}, {Walton}, {Arenou}, {Bastian}, {Cropper}, {Drimmel}, {Katz},
  {Lattanzi}, {Bakker}, {Cacciari}, {Casta{\~n}eda}, {Chaoul}, {Cheek},
  {Fabricius}, {Guerra}, {Holl}, {Masana}, {Messineo}, {Mowlavi},
  {Nienartowicz}, {Panuzzo}, {Riello}, {Seabroke}, {Th{\'e}venin},
  {Gracia-Abril}, {Comoretto}, {Garcia-Reinaldos}, {Teyssier}, {Altmann},
  {Andrae}, {Audard}, {Bellas-Velidis}, {Benson}, {Blomme}, {Burgess}, {Busso},
  {Clementini}, {Clotet}, {Creevey}, {Davidson}, {De Ridder}, {Delchambre},
  {Ducourant}, {Fern{\'a}ndez-Hern{\'a}ndez}, {Fouesneau}, {Fr{\'e}mat},
  {Garc{\'\i}a-Torres}, {Gonz{\'a}lez-N{\'u}{\~n}ez}, {Gonz{\'a}lez-Vidal},
  {Gosset}, {Guy}, {Halbwachs}, {Hambly}, {Harrison}, {Hodgkin}, {Hutton},
  {Jasniewicz}, {Jean-Antoine-Piccolo}, {Jordan}, {Korn}, {Krone-Martins},
  {Lanzafame}, {Lebzelter}, {L{\"o}}, {Manteiga}, {Marrese},
  {Mart{\'\i}n-Fleitas}, {Moitinho}, {Mora}, {Osinde}, {Pancino},
  {Recio-Blanco}, {Richards}, {Rimoldini}, {Robin}, {Sarro}, {Siopis}, {Smith},
  {Sozzetti}, {S{\"u}veges}, {Torra}, {van Reeven}, {Abbas}, {Abreu Aramburu},
  {Accart}, {Aerts}, {Altavilla}, {{\'A}lvarez}, {Alvarez}, {Alves},
  {Anderson}, {Andrei}, {Anglada Varela}, {Antiche}, {Antoja}, {Arcay},
  {Astraatmadja}, {Bach}, {Baker}, {Balaguer-N{\'u}{\~n}ez}, {Balm}, {Barache},
  {Barata}, {Barbato}, {Barblan}, {Barklem}, {Barrado}, {Barros}, {Barstow},
  {Bartholom{\'e} Mu{\~n}oz}, {Bassilana}, {Becciani}, {Bellazzini},
  {Berihuete}, {Bertone}, {Bianchi}, {Bienaym{\'e}}, {Blanco-Cuaresma}, {Boch},
  {Boeche}, {Bombrun}, {Borrachero}, {Bossini}, {Bouquillon}, {Bourda},
  {Bragaglia}, {Bramante}, {Breddels}, {Bressan}, {Brouillet},
  {Br{\"u}semeister}, {Brugaletta}, {Bucciarelli}, {Burlacu}, {Busonero},
  {Butkevich}, {Buzzi}, {Caffau}, {Cancelliere}, {Cannizzaro}, {Cantat-Gaudin},
  {Carballo}, {Carlucci}, {Carrasco}, {Casamiquela}, {Castellani},
  {Castro-Ginard}, {Charlot}, {Chemin}, {Chiavassa}, {Cocozza}, {Costigan},
  {Cowell}, \& {Crifo}}]{2018A&A...616A..13G}
{Gaia Collaboration}, {Spoto}, F., {Tanga}, P., {et~al.} 2018, \aap, 616, A13,
  \dodoi{10.1051/0004-6361/201832900}

\bibitem[{{Gaia Collaboration} {et~al.}(2023){Gaia Collaboration}, {Galluccio},
  {Delbo}, {De Angeli}, {Pauwels}, {Tanga}, {Mignard}, {Cellino}, {Brown},
  {Muinonen}, {Penttil{\"a}}, {Jordan}, {Vallenari}, {Prusti}, {de Bruijne},
  {Arenou}, {Babusiaux}, {Biermann}, {Creevey}, {Ducourant}, {Evans}, {Eyer},
  {Guerra}, {Hutton}, {Jordi}, {Klioner}, {Lammers}, {Lindegren}, {Luri},
  {Panem}, {Pourbaix}, {Randich}, {Sartoretti}, {Soubiran}, {Walton},
  {Bailer-Jones}, {Bastian}, {Drimmel}, {Jansen}, {Katz}, {Lattanzi}, {van
  Leeuwen}, {Bakker}, {Cacciari}, {Casta{\~n}eda}, {Fabricius}, {Fouesneau},
  {Fr{\'e}mat}, {Guerrier}, {Heiter}, {Masana}, {Messineo}, {Mowlavi},
  {Nicolas}, {Nienartowicz}, {Pailler}, {Panuzzo}, {Riclet}, {Roux},
  {Seabroke}, {Sordo}, {Th{\'e}venin}, {Gracia-Abril}, {Portell}, {Teyssier},
  {Altmann}, {Andrae}, {Audard}, {Bellas-Velidis}, {Benson}, {Berthier},
  {Blomme}, {Burgess}, {Busonero}, {Busso}, {C{\'a}novas}, {Carry}, {Cheek},
  {Clementini}, {Damerdji}, {Davidson}, {de Teodoro}, {Nu{\~n}ez Campos},
  {Delchambre}, {Dell'Oro}, {Esquej}, {Fern{\'a}ndez-Hern{\'a}ndez}, {Fraile},
  {Garabato}, {Garc{\'\i}a-Lario}, {Gosset}, {Haigron}, {Halbwachs}, {Hambly},
  {Harrison}, {Hern{\'a}ndez}, {Hestroffer}, {Hodgkin}, {Holl}, {Jan{\ss}en},
  {Jevardat de Fombelle}, {Krone-Martins}, {Lanzafame}, {L{\"o}ffler},
  {Marchal}, {Marrese}, {Moitinho}, {Osborne}, {Pancino}, {Recio-Blanco},
  {Reyl{\'e}}, {Riello}, {Rimoldini}, {Roegiers}, {Rybizki}, {Sarro}, {Siopis},
  {Smith}, {Sozzetti}, {Utrilla}, {van Leeuwen}, {Abbas}, {{\'A}brah{\'a}m},
  {Abreu Aramburu}, {Aerts}, {Aguado}, {Ajaj}, {Aldea-Montero}, {Altavilla},
  {{\'A}lvarez}, {Alves}, {Anderson}, {Anglada Varela}, {Antoja}, {Baines},
  {Baker}, {Balaguer-N{\'u}{\~n}ez}, {Balbinot}, {Balog}, {Barache}, {Barbato},
  {Barros}, {Barstow}, {Bartolom{\'e}}, {Bassilana}, {Bauchet}, {Becciani},
  {Bellazzini}, {Berihuete}, {Bernet}, {Bertone}, {Bianchi}, {Binnenfeld},
  {Blanco-Cuaresma}, {Boch}, {Bombrun}, {Bossini}, {Bouquillon}, {Bragaglia},
  {Bramante}, {Breedt}, {Bressan}, {Brouillet}, {Brugaletta}, {Bucciarelli},
  {Burlacu}, {Butkevich}, {Buzzi}, {Caffau}, {Cancelliere}, {Cantat-Gaudin},
  {Carballo}, {Carlucci}, {Carnerero}, {Carrasco}, {Casamiquela}, {Castellani},
  {Castro-Ginard}, {Chaoul}, {Charlot}, {Chemin}, {Chiaramida}, {Chiavassa},
  {Chornay}, {Comoretto}, {Contursi}, {Cooper}, {Cornez}, {Cowell}, {Crifo},
  {Cropper}, {Crosta}, {Crowley}, {Dafonte}, {Dapergolas}, {David}, {de
  Laverny}, {De Luise}, {De March}, \& {De Ridder}}]{2023A&A...674A..35G}
{Gaia Collaboration}, {Galluccio}, L., {Delbo}, M., {et~al.} 2023, \aap, 674,
  A35, \dodoi{10.1051/0004-6361/202243791}

\bibitem[{{Gaia Collaboration} {et~al.}(2026{\natexlab{a}}){Gaia
  Collaboration}, {Brown}, {Vallenari}, {Sahlmann}, {de Bruijne}, {Prusti},
  {Arenou}, {Babusiaux}, {Bakker}, {Barbier}, {Biermann}, {Creevey},
  {Ducourant}, {Evans}, {Eyer}, {Jordi}, {Klioner}, {Lammers}, {Lindegren},
  {Luri}, {Mignard}, {Randich}, {Sartoretti}, {Smiljanic}, {Tanga}, {Teyssier},
  {Walton}, {Aerts}, {Bailer-Jones}, {Bastian}, {Cropper}, {Drimmel}, {Hutton},
  {Jansen}, {Katz}, {Lattanzi}, {Nicolas}, {Soubiran}, {Th{\'e}venin}, {van
  Leeuwen}, {Andrae}, {Audard}, {Blomme}, {Casta{\~n}eda}, {De Angeli},
  {Fabricius}, {Fouesneau}, {Fr{\'e}mat}, {Galluccio}, {Guerrier}, {Heiter},
  {Masana}, {Messineo}, {Nienartowicz}, {Pailler}, {Panuzzo}, {Roux},
  {Seabroke}, {Sordo}, {Gracia-Abril}, {Mora}, {Portell}, {Altmann}, {Benson},
  {Berthier}, {Burgess}, {Busonero}, {Busso}, {Cacciari}, {C{\'a}novas},
  {Carrasco}, {Carry}, {Cellino}, {Cheek}, {Clementini}, {Damerdji},
  {Davidson}, {de Teodoro}, {Delchambre}, {Dell'Oro}, {Fraile Garcia},
  {Garabato}, {Garc{\'\i}a-Lario}, {Garralda Torres}, {Gavras}, {Haigron},
  {Hambly}, {Harrison}, {Hatzidimitriou}, {Hern{\'a}ndez}, {Hestroffer},
  {Hodgkin}, {Holl}, {Jamal}, {Jevardat de Fombelle}, {Jordan},
  {Krone-Martins}, {Lanzafame}, {Lobel}, {L{\"o}ffler}, {Lorca}, {Marchal},
  {Marrese}, {Moitinho}, {Montegriffo}, {Muinonen}, {Nu{\~n}ez Campos},
  {Oreshina-Slezak}, {Osborne}, {Pancino}, {Pauwels}, {Recio-Blanco}, {Riello},
  {Robin}, {Roegiers}, {Sarro}, {Siopis}, {Smith}, {Sozzetti}, {Utrilla},
  {Weingrill}, {Zhao}, {Abbas}, {{\'A}brah{\'a}m}, {Abreu Aramburu}, {Ahmed},
  {Akhmetov}, {Alessi}, {Almeida}, {Altavilla}, {{\'A}lvarez}, {Anders},
  {Anderson}, {Anglada Varela}, {Antoja}, {Baig}, {Baines}, {Bakaev}, {Baker},
  {Balaguer-N{\'u}{\~n}ez}, {Balog}, {Barache}, {Barbieri}, {Barstow},
  {Bartolom{\'e}}, {Bashi}, {Bassilana}, {Baudeau}, {Becciani},
  {Bellas-Velidis}, {Bellazzini}, {Beordo}, {Bernet}, {Bertolotto}, {Bertone},
  {Bianchi}, {Binnenfeld}, {Bland-Hawthorn}, {Boch}, {Boeche}, {Boix Duran},
  {Bombrun}, {Bossini}, {Bouquillon}, {Bragaglia}, {Braine}, {Bramante},
  {Breedt}, {Brouillet}, {Bucciarelli}, {Butkevich}, {Buzzi}, {Caballero},
  {Cabezas}, {Caffau}, {Cancelliere}, {Cantat-Gaudin}, {Cantero Mitjans},
  {Capilla Guilarte}, {Carballo}, {Carlucci}, {Carnerero}, {Casamiquela},
  {Casey}, {Cassam-Chena{\"\i}}, {Castellani}, {Castro-Ginard}, {Cesare},
  {Chamarthi}, {Charlot}, {Chaudet}, {Chemin}, {Chiavassa}, {Chornay},
  {Chosson}, {Chritin}, {Cooper}, {Cornez}, {Couanon}, \&
  {Cowell}}]{2026arXiv261206191G}
{Gaia Collaboration}, {Brown}, A.~G.~A., {Vallenari}, A., {et~al.}
  2026{\natexlab{a}}, arXiv e-prints, arXiv:2612.06191,
  \dodoi{10.48550/arXiv.2612.06191}

\bibitem[{{Gaia Collaboration} {et~al.}(2026{\natexlab{b}}){Gaia
  Collaboration}, {Tanga}, {Lainey}, {Liberato}, {Liu}, {Mignard}, {Spoto},
  {Granvik}, {Hestroffer}, {Muinonen}, {Pauwels}, {Zalma}, {Barbier},
  {Berthier}, {Cellino}, {Carry}, {David}, {Delbo}, {Dell'Oro}, {Fouron},
  {Galluccio}, {Klioner}, {Ordenovic}, {Oreshina-Slezak}, {Polidoro}, {Roux},
  {Siltala}, {Thuillot}, {Brown}, {Vallenari}, {Sahlmann}, {de Bruijne},
  {Prusti}, {Arenou}, {Babusiaux}, {Bakker}, {Biermann}, {Creevey},
  {Ducourant}, {Evans}, {Eyer}, {Jordi}, {Lammers}, {Lindegren}, {Luri},
  {Randich}, {Sartoretti}, {Smiljanic}, {Teyssier}, {Walton}, {Aerts},
  {Bailer-Jones}, {Bastian}, {Cropper}, {Drimmel}, {Hutton}, {Jansen}, {Katz},
  {Lattanzi}, {Nicolas}, {Soubiran}, {Th{\'e}venin}, {van Leeuwen}, {Andrae},
  {Audard}, {Blomme}, {Casta{\~n}eda}, {De Angeli}, {Fabricius}, {Fouesneau},
  {Fr{\'e}mat}, {Guerrier}, {Heiter}, {Masana}, {Messineo}, {Nienartowicz},
  {Pailler}, {Panuzzo}, {Seabroke}, {Sordo}, {Gracia-Abril}, {Mora}, {Portell},
  {Altmann}, {Benson}, {Burgess}, {Busonero}, {Busso}, {C{\'a}novas},
  {Carrasco}, {Cheek}, {Clementini}, {Damerdji}, {Davidson}, {de Teodoro},
  {Delchambre}, {Fraile Garcia}, {Garabato}, {Garc{\'\i}a-Lario}, {Garralda
  Torres}, {Gavras}, {Haigron}, {Hambly}, {Harrison}, {Hatzidimitriou},
  {Hern{\'a}ndez}, {Hodgkin}, {Holl}, {Jamal}, {Jevardat de Fombelle},
  {Jordan}, {Krone-Martins}, {Lanzafame}, {Lobel}, {L{\"o}ffler}, {Lorca},
  {Marchal}, {Marrese}, {Moitinho}, {Montegriffo}, {Nu{\~n}ez Campos},
  {Osborne}, {Pancino}, {Recio-Blanco}, {Riello}, {Robin}, {Roegiers}, {Sarro},
  {Siopis}, {Smith}, {Sozzetti}, {Utrilla}, {Weingrill}, {Zhao}, {Abbas},
  {{\'A}brah{\'a}m}, {Abreu Aramburu}, {Ahmed}, {Akhmetov}, {Alessi},
  {Almeida}, {Altavilla}, {{\'A}lvarez}, {Anderson}, {Anglada Varela},
  {Antoja}, {Baig}, {Baines}, {Baker}, {Balaguer-N{\'u}{\~n}ez}, {Balog},
  {Barache}, {Barbieri}, {Barstow}, {Bartolom{\'e}}, {Bashi}, {Bassilana},
  {Baudeau}, {Becciani}, {Bellazzini}, {Beordo}, {Bernet}, {Bertolotto},
  {Bertone}, {Bianchi}, {Binnenfeld}, {Bland-Hawthorn}, {Boch}, {Boeche}, {Boix
  Duran}, {Bombrun}, {Bossini}, {Bouquillon}, {Braine}, {Bramante}, {Breedt},
  {Brouillet}, {Bucciarelli}, {Butkevich}, {Buzzi}, {Caballero}, {Cabezas},
  {Caffau}, {Cancelliere}, {Cantat-Gaudin}, {Cantero Mitjans}, {Capilla
  Guilarte}, {Carballo}, {Carnerero}, {Casamiquela}, {Casey}, {Castellani},
  {Castro-Ginard}, {Cesare}, {Chamarthi}, {Charlot}, {Chaudet}, {Chemin},
  {Chiavassa}, \& {Chornay}}]{2026arXiv261204628G}
{Gaia Collaboration}, {Tanga}, P., {Lainey}, V., {et~al.} 2026{\natexlab{b}},
  arXiv e-prints, arXiv:2612.04628, \dodoi{10.48550/arXiv.2612.04628}

\bibitem[{{Hanu{\v{s}}} {et~al.}(2017){Hanu{\v{s}}}, {Viikinkoski}, {Marchis},
  {{\v{D}}urech}, {Kaasalainen}, {Delbo'}, {Herald}, {Frappa}, {Hayamizu},
  {Kerr}, {Preston}, {Timerson}, {Dunham}, \& {Talbot}}]{2017A&A...601A.114H}
{Hanu{\v{s}}}, J., {Viikinkoski}, M., {Marchis}, F., {et~al.} 2017, \aap, 601,
  A114, \dodoi{10.1051/0004-6361/201629956}

\bibitem[{{Harris}(1998)}]{1998Icar..131..291H}
{Harris}, A.~W. 1998, \icarus, 131, 291, \dodoi{10.1006/icar.1997.5865}

\bibitem[{{Herald} {et~al.}(2020){Herald}, {Gault}, {Anderson}, {Dunham},
  {Frappa}, {Hayamizu}, {Kerr}, {Miyashita}, {Moore}, {Pavlov}, {Preston},
  {Talbot}, \& {Timerson}}]{2020MNRAS.499.4570H}
{Herald}, D., {Gault}, D., {Anderson}, R., {et~al.} 2020, \mnras, 499, 4570,
  \dodoi{10.1093/mnras/staa3077}

\bibitem[{{Kaasalainen} \& {Lamberg}(2006)}]{2006InvPr..22..749K}
{Kaasalainen}, M., \& {Lamberg}, L. 2006, Inverse Problems, 22, 749,
  \dodoi{10.1088/0266-5611/22/3/002}

\bibitem[{{Kaasalainen} \& {Torppa}(2001)}]{2001Icar..153...24K}
{Kaasalainen}, M., \& {Torppa}, J. 2001, \icarus, 153, 24,
  \dodoi{10.1006/icar.2001.6673}

\bibitem[{{Liberato} {et~al.}(2024){Liberato}, {Tanga}, {Mary}, {Minker},
  {Carry}, {Spoto}, {Bartczak}, {Sicardy}, {Oszkiewicz}, \&
  {Desmars}}]{2024A&A...688A..50L}
{Liberato}, L., {Tanga}, P., {Mary}, D., {et~al.} 2024, \aap, 688, A50,
  \dodoi{10.1051/0004-6361/202349122}

\bibitem[{{Mainzer} {et~al.}(2011){Mainzer}, {Grav}, {Masiero}, {Bauer},
  {Wright}, {Cutri}, {McMillan}, {Cohen}, {Ressler}, \&
  {Eisenhardt}}]{2011ApJ...736..100M}
{Mainzer}, A., {Grav}, T., {Masiero}, J., {et~al.} 2011, \apj, 736, 100,
  \dodoi{10.1088/0004-637X/736/2/100}

\bibitem[{{Marchis} {et~al.}(2014){Marchis}, {Durech}, {Castillo-Rogez},
  {Vachier}, {Cuk}, {Berthier}, {Wong}, {Kalas}, {Duchene}, {van Dam},
  {Hamanowa}, \& {Viikinkoski}}]{2014ApJ...783L..37M}
{Marchis}, F., {Durech}, J., {Castillo-Rogez}, J., {et~al.} 2014, \apjl, 783,
  L37, \dodoi{10.1088/2041-8205/783/2/L37}

\bibitem[{{Marchis} {et~al.}(2021){Marchis}, {Jorda}, {Vernazza}, {Bro{\v{z}}},
  {Hanu{\v{s}}}, {Ferrais}, {Vachier}, {Rambaux}, {Marsset}, {Viikinkoski},
  {Jehin}, {Benseguane}, {Podlewska-Gaca}, {Carry}, {Drouard}, {Fauvaud},
  {Birlan}, {Berthier}, {Bartczak}, {Dumas}, {Dudzi{\'n}ski}, {{\v{D}}urech},
  {Castillo-Rogez}, {Cipriani}, {Colas}, {Fetick}, {Fusco}, {Grice},
  {Kryszczynska}, {Lamy}, {Marciniak}, {Michalowski}, {Michel}, {Pajuelo},
  {Santana-Ros}, {Tanga}, {Vigan}, {Witasse}, \& {Yang}}]{2021A&A...653A..57M}
{Marchis}, F., {Jorda}, L., {Vernazza}, P., {et~al.} 2021, \aap, 653, A57,
  \dodoi{10.1051/0004-6361/202140874}

\bibitem[{{Masiero} {et~al.}(2011){Masiero}, {Mainzer}, {Grav}, {Bauer},
  {Cutri}, {Dailey}, {Eisenhardt}, {McMillan}, {Spahr}, {Skrutskie}, {Tholen},
  {Walker}, {Wright}, {DeBaun}, {Elsbury}, {Gautier}, {Gomillion}, \&
  {Wilkins}}]{2011ApJ...741...68M}
{Masiero}, J.~R., {Mainzer}, A.~K., {Grav}, T., {et~al.} 2011, \apj, 741, 68,
  \dodoi{10.1088/0004-637X/741/2/68}

\bibitem[{{Nimmo} {et~al.}(2017){Nimmo}, {Umurhan}, {Lisse}, {Bierson},
  {Lauer}, {Buie}, {Throop}, {Kammer}, {Roberts}, {McKinnon}, {Zangari},
  {Moore}, {Stern}, {Young}, {Weaver}, {Olkin}, \&
  {Ennico}}]{2017Icar..287...12N}
{Nimmo}, F., {Umurhan}, O., {Lisse}, C.~M., {et~al.} 2017, \icarus, 287, 12,
  \dodoi{10.1016/j.icarus.2016.06.027}

\bibitem[{{Ortiz} {et~al.}(2017){Ortiz}, {Santos-Sanz}, {Sicardy},
  {Benedetti-Rossi}, {B{\'e}rard}, {Morales}, {Duffard}, {Braga-Ribas}, {Hopp},
  {Ries}, {Nascimbeni}, {Marzari}, {Granata}, {P{\'a}l}, {Kiss}, {Pribulla},
  {Kom{\v{z}}{\'\i}k}, {Hornoch}, {Pravec}, {Bacci}, {Maestripieri}, {Nerli},
  {Mazzei}, {Bachini}, {Martinelli}, {Succi}, {Ciabattari}, {Mikuz},
  {Carbognani}, {Gaehrken}, {Mottola}, {Hellmich}, {Rommel},
  {Fern{\'a}ndez-Valenzuela}, {Campo Bagatin}, {Cikota}, {Cikota}, {Lecacheux},
  {Vieira-Martins}, {Camargo}, {Assafin}, {Colas}, {Behrend}, {Desmars},
  {Meza}, {Alvarez-Candal}, {Beisker}, {Gomes-Junior}, {Morgado}, {Roques},
  {Vachier}, {Berthier}, {Mueller}, {Madiedo}, {Unsalan}, {Sonbas}, {Karaman},
  {Erece}, {Koseoglu}, {Ozisik}, {Kalkan}, {Guney}, {Niaei}, {Satir},
  {Yesilyaprak}, {Puskullu}, {Kabas}, {Demircan}, {Alikakos}, {Charmandaris},
  {Leto}, {Ohlert}, {Christille}, {Szak{\'a}ts}, {Tak{\'a}csn{\'e} Farkas},
  {Varga-Vereb{\'e}lyi}, {Marton}, {Marciniak}, {Bartczak}, {Santana-Ros},
  {Butkiewicz-B{\k{a}}k}, {Dudzi{\'n}ski}, {Al{\'\i}-Lagoa}, {Gazeas},
  {Tzouganatos}, {Paschalis}, {Tsamis}, {S{\'a}nchez-Lavega},
  {P{\'e}rez-Hoyos}, {Hueso}, {Guirado}, {Peris}, \&
  {Iglesias-Marzoa}}]{2017Natur.550..219O}
{Ortiz}, J.~L., {Santos-Sanz}, P., {Sicardy}, B., {et~al.} 2017, \nat, 550,
  219, \dodoi{10.1038/nature24051}

\bibitem[{{Ostro} \& {Connelly}(1984)}]{1984Icar...57..443O}
{Ostro}, S.~J., \& {Connelly}, R. 1984, \icarus, 57, 443,
  \dodoi{10.1016/0019-1035(84)90129-5}

\bibitem[{{Park} {et~al.}(2016){Park}, {Konopliv}, {Bills}, {Rambaux},
  {Castillo-Rogez}, {Raymond}, {Vaughan}, {Ermakov}, {Zuber}, {Fu}, {Toplis},
  {Russell}, {Nathues}, \& {Preusker}}]{2016Natur.537..515P}
{Park}, R.~S., {Konopliv}, A.~S., {Bills}, B.~G., {et~al.} 2016, \nat, 537,
  515, \dodoi{10.1038/nature18955}

\bibitem[{{Porco} {et~al.}(2003){Porco}, {West}, {McEwen}, {Del Genio},
  {Ingersoll}, {Thomas}, {Squyres}, {Dones}, {Murray}, {Johnson}, {Burns},
  {Brahic}, {Neukum}, {Veverka}, {Barbara}, {Denk}, {Evans}, {Ferrier},
  {Geissler}, {Helfenstein}, {Roatsch}, {Throop}, {Tiscareno}, \&
  {Vasavada}}]{2003Sci...299.1541P}
{Porco}, C.~C., {West}, R.~A., {McEwen}, A., {et~al.} 2003, Science, 299, 1541,
  \dodoi{10.1126/science.1079462}

\bibitem[{{Rowell} {et~al.}(2021){Rowell}, {Davidson}, {Lindegren}, {van
  Leeuwen}, {Casta{\~n}eda}, {Fabricius}, {Bastian}, {Hambly}, {Hern{\'a}ndez},
  {Bombrun}, {Evans}, {De Angeli}, {Riello}, {Busonero}, {Crowley}, {Mora},
  {Lammers}, {Gracia}, {Portell}, {Biermann}, \& {Brown}}]{2021A&A...649A..11R}
{Rowell}, N., {Davidson}, M., {Lindegren}, L., {et~al.} 2021, \aap, 649, A11,
  \dodoi{10.1051/0004-6361/202039448}

\bibitem[{{Russell} {et~al.}(2012){Russell}, {Raymond}, {Coradini}, {McSween},
  {Zuber}, {Nathues}, {De Sanctis}, {Jaumann}, {Konopliv}, {Preusker}, {Asmar},
  {Park}, {Gaskell}, {Keller}, {Mottola}, {Roatsch}, {Scully}, {Smith},
  {Tricarico}, {Toplis}, {Christensen}, {Feldman}, {Lawrence}, {McCoy},
  {Prettyman}, {Reedy}, {Sykes}, \& {Titus}}]{2012Sci...336..684R}
{Russell}, C.~T., {Raymond}, C.~A., {Coradini}, A., {et~al.} 2012, Science,
  336, 684, \dodoi{10.1126/science.1219381}

\bibitem[{{Shepard} {et~al.}(2018){Shepard}, {Timerson}, {Scheeres}, {Benner},
  {Giorgini}, {Howell}, {Magri}, {Nolan}, {Springmann}, {Taylor}, \&
  {Virkki}}]{2018Icar..311..197S}
{Shepard}, M.~K., {Timerson}, B., {Scheeres}, D.~J., {et~al.} 2018, \icarus,
  311, 197, \dodoi{10.1016/j.icarus.2018.04.002}

\bibitem[{{Sicardy} {et~al.}(2011){Sicardy}, {Ortiz}, {Assafin}, {Jehin},
  {Maury}, {Lellouch}, {Hutton}, {Braga-Ribas}, {Colas}, {Hestroffer},
  {Lecacheux}, {Roques}, {Santos-Sanz}, {Widemann}, {Morales}, {Duffard},
  {Thirouin}, {Castro-Tirado}, {Jel{\'\i}nek}, {Kub{\'a}nek}, {Sota},
  {S{\'a}nchez-Ram{\'\i}rez}, {Andrei}, {Camargo}, {da Silva Neto}, {Gomes},
  {Martins}, {Gillon}, {Manfroid}, {Tozzi}, {Harlingten}, {Saravia}, {Behrend},
  {Mottola}, {Melendo}, {Peris}, {Fabregat}, {Madiedo}, {Cuesta}, {Eibe},
  {Ull{\'a}n}, {Organero}, {Pastor}, {de Los Reyes}, {Pedraz}, {Castro}, {de La
  Cueva}, {Muler}, {Steele}, {Cebri{\'a}n}, {Monta{\~n}{\'e}s-Rodr{\'\i}guez},
  {Oscoz}, {Weaver}, {Jacques}, {Corradi}, {Santos}, {Reis}, {Milone},
  {Emilio}, {Guti{\'e}rrez}, {V{\'a}zquez}, \&
  {Hern{\'a}ndez-Toledo}}]{2011Natur.478..493S}
{Sicardy}, B., {Ortiz}, J.~L., {Assafin}, M., {et~al.} 2011, \nat, 478, 493,
  \dodoi{10.1038/nature10550}

\bibitem[{{Tanga} \& {Delbo}(2007)}]{2007A&A...474.1015T}
{Tanga}, P., \& {Delbo}, M. 2007, \aap, 474, 1015,
  \dodoi{10.1051/0004-6361:20077470}

\bibitem[{{Tanga} {et~al.}(2003){Tanga}, {Hestroffer}, {Cellino}, {Lattanzi},
  {Di Martino}, \& {Zappal{\`a}}}]{2003A&A...401..733T}
{Tanga}, P., {Hestroffer}, D., {Cellino}, A., {et~al.} 2003, \aap, 401, 733,
  \dodoi{10.1051/0004-6361:20030032}

\bibitem[{{Tanga} {et~al.}(2023){Tanga}, {Pauwels}, {Mignard}, {Muinonen},
  {Cellino}, {David}, {Hestroffer}, {Spoto}, {Berthier}, {Guiraud}, {Roux},
  {Carry}, {Delbo}, {Dell'Oro}, {Fouron}, {Galluccio}, {Jonckheere}, {Klioner},
  {Lefustec}, {Liberato}, {Ord{\'e}novic}, {Oreshina-Slezak}, {Penttil{\"a}},
  {Pailler}, {Panem}, {Petit}, {Portell}, {Poujoulet}, {Thuillot}, {Van
  Hemelryck}, {Burlacu}, {Lasne}, \& {Managau}}]{2023A&A...674A..12T}
{Tanga}, P., {Pauwels}, T., {Mignard}, F., {et~al.} 2023, \aap, 674, A12,
  \dodoi{10.1051/0004-6361/202243796}

\bibitem[{{Thomas}(1988)}]{1988Icar...73..427T}
{Thomas}, P.~C. 1988, \icarus, 73, 427, \dodoi{10.1016/0019-1035(88)90054-1}

\bibitem[{{Thomas}(2010)}]{2010Icar..208..395T}
---. 2010, \icarus, 208, 395, \dodoi{10.1016/j.icarus.2010.01.025}

\bibitem[{{Usui} {et~al.}(2011){Usui}, {Kuroda}, {M{\"u}ller}, {Hasegawa},
  {Ishiguro}, {Ootsubo}, {Ishihara}, {Kataza}, {Takita}, {Oyabu}, {Ueno},
  {Matsuhara}, \& {Onaka}}]{2011PASJ...63.1117U}
{Usui}, F., {Kuroda}, D., {M{\"u}ller}, T.~G., {et~al.} 2011, \pasj, 63, 1117,
  \dodoi{10.1093/pasj/63.5.1117}

\bibitem[{{{\v{D}}urech} \& {Hanu{\v{s}}}(2023)}]{2023A&A...675A..24D}
{{\v{D}}urech}, J., \& {Hanu{\v{s}}}, J. 2023, \aap, 675, A24,
  \dodoi{10.1051/0004-6361/202345889}

\bibitem[{{{\v{D}}urech} {et~al.}(2018){{\v{D}}urech}, {Hanu{\v{s}}}, \&
  {Al{\'\i}-Lagoa}}]{2018A&A...617A..57D}
{{\v{D}}urech}, J., {Hanu{\v{s}}}, J., \& {Al{\'\i}-Lagoa}, V. 2018, \aap, 617,
  A57, \dodoi{10.1051/0004-6361/201833437}

\bibitem[{{{\v{D}}urech} {et~al.}(2019){{\v{D}}urech}, {Hanu{\v{s}}}, \&
  {Van{\v{c}}o}}]{2019A&A...631A...2D}
{{\v{D}}urech}, J., {Hanu{\v{s}}}, J., \& {Van{\v{c}}o}, R. 2019, \aap, 631,
  A2, \dodoi{10.1051/0004-6361/201936341}

\bibitem[{{Vernazza} {et~al.}(2021){Vernazza}, {Ferrais}, {Jorda},
  {Hanu{\v{s}}}, {Carry}, {Marsset}, {Bro{\v{z}}}, {Fetick}, {Viikinkoski},
  {Marchis}, {Vachier}, {Drouard}, {Fusco}, {Birlan}, {Podlewska-Gaca},
  {Rambaux}, {Neveu}, {Bartczak}, {Dudzi{\'n}ski}, {Jehin}, {Beck}, {Berthier},
  {Castillo-Rogez}, {Cipriani}, {Colas}, {Dumas}, {{\v{D}}urech}, {Grice},
  {Kaasalainen}, {Kryszczynska}, {Lamy}, {Le Coroller}, {Marciniak},
  {Michalowski}, {Michel}, {Santana-Ros}, {Tanga}, {Vigan}, {Witasse}, {Yang},
  {Antonini}, {Audejean}, {Aurard}, {Behrend}, {Benkhaldoun}, {Bosch},
  {Chapman}, {Dalmon}, {Fauvaud}, {Hamanowa}, {Hamanowa}, {His}, {Jones},
  {Kim}, {Kim}, {Krajewski}, {Labrevoir}, {Leroy}, {Livet}, {Molina},
  {Montaigut}, {Oey}, {Payre}, {Reddy}, {Sabin}, {Sanchez}, \&
  {Socha}}]{2021A&A...654A..56V}
{Vernazza}, P., {Ferrais}, M., {Jorda}, L., {et~al.} 2021, \aap, 654, A56,
  \dodoi{10.1051/0004-6361/202141781}

\bibitem[{{Warner} {et~al.}(2009){Warner}, {Harris}, \&
  {Pravec}}]{2009Icar..202..134W}
{Warner}, B.~D., {Harris}, A.~W., \& {Pravec}, P. 2009, \icarus, 202, 134,
  \dodoi{10.1016/j.icarus.2009.02.003}

\end{thebibliography}
